\pdfoutput=1
\documentclass[preprint,11pt,authoryear]{elsarticle}

\usepackage[letterpaper,margin=1in]{geometry}
\usepackage{amsmath,amssymb,amsfonts,amsthm,bm,mathtools}
\usepackage{mathrsfs}
\usepackage{booktabs,multirow,array,tabularx,longtable}
\usepackage{makecell}
\usepackage{threeparttable}
\usepackage{microtype}
\usepackage{enumitem}
\usepackage{graphicx}
\usepackage{xurl}
\usepackage{setspace}
\usepackage{float}
\usepackage{placeins}
\usepackage{algorithm}
\usepackage{algpseudocode}
\usepackage{caption}
\usepackage{subcaption}
\usepackage[table]{xcolor}
\definecolor{notationshade}{HTML}{EFEFEF}
\usepackage{chngcntr}

\usepackage[hidelinks,hyperfootnotes=false]{hyperref}

\journal{arXiv}
\myfooter[L]{Preprint submitted to arXiv}

\AtBeginDocument{\setlength{\abovedisplayskip}{8pt plus 5pt minus 2pt}\setlength{\belowdisplayskip}{8pt plus 5pt minus 2pt}\setlength{\abovedisplayshortskip}{4pt plus 3pt minus 1pt}\setlength{\belowdisplayshortskip}{6pt plus 3pt minus 1pt}\setlength{\jot}{3pt plus 1.5pt}}
\setlist[itemize]{leftmargin=1.6em,itemsep=2pt,topsep=4pt}
\setlist[enumerate]{leftmargin=1.6em,itemsep=2pt,topsep=4pt}
\allowdisplaybreaks
\newcommand{\R}{\mathbb{R}}
\newcommand{\mc}{\mathcal}

\newcommand{\argmax}{\operatorname*{arg\,max}}

\newcommand{\ck}{\(\checkmark\)}
\newcolumntype{L}[1]{>{\raggedright\arraybackslash}p{#1}}
\newcolumntype{C}{w{c}{16.9pt}}

\theoremstyle{plain}
\newtheorem{theorem}{Theorem}[section]
\newtheorem{proposition}[theorem]{Proposition}
\newtheorem{lemma}[theorem]{Lemma}
\newtheorem{corollary}[theorem]{Corollary}

\theoremstyle{definition}

\theoremstyle{remark}
\newtheorem{remark}[theorem]{Remark}

\makeatletter
\newcommand{\setupSingleDocAppendix}{\clearpage
  \appendix
  \setcounter{table}{0}\setcounter{figure}{0}\setcounter{algorithm}{0}\setcounter{theorem}{0}\@addtoreset{table}{section}\@addtoreset{figure}{section}\@addtoreset{algorithm}{section}\@addtoreset{theorem}{section}\gdef\thetable{\@Alph\c@section.\arabic{table}}\gdef\thefigure{\@Alph\c@section.\arabic{figure}}\gdef\thealgorithm{\@Alph\c@section.\arabic{algorithm}}\gdef\thetheorem{\@Alph\c@section.\arabic{theorem}}\renewcommand{\theHsection}{app.\Alph{section}}\renewcommand{\theHsubsection}{app.\Alph{section}.\arabic{subsection}}\renewcommand{\theHequation}{app.\Alph{section}.\arabic{equation}}\renewcommand{\theHtable}{app.\Alph{section}.\arabic{table}}\renewcommand{\theHfigure}{app.\Alph{section}.\arabic{figure}}\renewcommand{\theHalgorithm}{app.\Alph{section}.\arabic{algorithm}}\renewcommand{\theHtheorem}{app.\Alph{section}.\arabic{theorem}}}
\makeatother

\begin{document}

\begin{frontmatter}

\title{Robust stochastic optimization for staged road restoration and post-disaster relief transportation}

\author{Bicong Wang}
\author{Zhen Yang}
\author{Yantong Li}

\nonumnote{\textit{Bicong Wang,} School of Management, Xi'an Jiaotong University}
\nonumnote{\textit{Zhen Yang (corresponding author),} School of Management, Xi'an Jiaotong University}
\nonumnote{\textit{Yantong Li,} School of Maritime Economics and Management, Dalian Maritime University}

\begin{abstract}
Post-disaster relief performance depends critically on road network capacity, making the restoration of damaged links essential to transportation resilience. Existing studies, however, oversimplify repair processes or prematurely incorporate unavailable capacity into early-response decisions, often yielding infeasible plans. We propose a disaster-level robust stochastic model integrating pre-disaster preparedness, pre-restoration dispatch, repair-material staging, road restoration, and follow-up service along a causal response timeline. Post-restoration road capacity is governed by staged repair-material flow and node-level allocation constraints, ensuring that each staged unit supports at most one link and restored capacity serves follow-up transportation only after repair requirements are satisfied. The stochastic component captures fixed or interval disaster-severity probabilities, while the robust component characterizes level-dependent uncertainties in road availability, travel-time-related transport cost, and residual repair requirements over finite scenario sets. We develop an exact nested decomposition algorithm that iteratively refines a restricted master and establishes optimality via complete scenario-set evaluation. Numerical experiments confirm that omitting restoration chronology or material conservation yields invalid plans. Relative to deterministic and mean-severity baseline cases, the proposed design ensures critical supply, lowers tail recourse costs, and exhibits more gradual service degradation under intensifying disasters, while incurring substantially lower preparedness costs than a pooled robust policy. Operational sensitivity analyses further guide preparedness and restoration policy.
\end{abstract}


\end{frontmatter}

\section{Introduction}
\label{sec:intro}

The efficiency of post-disaster relief supply depends critically on road network capacity. During disasters, however, bridges, gateway links, and arterial roads often sustain partial or complete loss of traffic capacity at the exact moment relief demand surges across affected areas \citep{AltayGreen2006,GalindoBatta2013,AkbariShiriSalman2021}. Studies of large-scale urban emergency staging and disrupted relief operations confirm that hazard-induced infrastructure damage and uncertain demand conditions severely undermine network accessibility and timely aid delivery \citep{BayramYaman2024,ZhangMenglingZhangYanziJiaoWang2023}. Early response must therefore rely on the surviving road network, supplemented only by limited aerial-bypass capacity.

Restored road capacity becomes usable only through a causal operational chain: repair material must first reach accessible staging nodes over the surviving road network, be allocated to damaged roads without double counting, and be consumed to satisfy link-level repair requirements before follow-up relief flows can traverse the reopened links \citep{GarciaAlvizGalindoArellanaYiePinedo2021,KunduSheuKuo2022}. A damaged bridge or gateway road may appear highly attractive to repair because it reconnects multiple demand nodes simultaneously, yet selecting that road does not by itself make its recovered capacity available. Planning models that omit this material pathway or anticipate post-restoration capacity prematurely can produce physically infeasible schedules and distort depot activation, repair-material staging, restoration priorities, and the balance between immediate and follow-up relief \citep{RawlsTurnquist2010,SanciDaskin2021,MorenoMunariAlem2024}.

Prior work on relief prepositioning \citep{SalmeronApte2010,Noyan2012,ShehadehTucker2022}, disrupted-network distribution \citep{LiuKanglinZhangHengliangZhangZhihai2021,WangYangYangGao2023,CheLiFChuCChu2024}, and road restoration \citep{AkbariShiriSalman2021,SanciDaskin2021,ShahverdiMillerHooksIsaac2025} addresses important pieces of this challenge, yet the operational chain linking repair-resource accessibility to staged capacity restoration remains incompletely modeled. We address this gap by formulating disaster-resilient relief transportation as a joint planning problem that coordinates pre-disaster preparedness, pre-restoration service, repair-material staging, road restoration, and follow-up service across three causal decision layers. Before the disaster, the planner activates depots and prepositions relief inventory and repair material. Once the initial disruption is observed, pre-restoration ground and complementary aerial-bypass dispatches \citep{YinYangYuWangCheng2023,JinNgZhangLiuZhangXu2024,XinWangZhang2025} share the surviving road capacity with repair-material movements to accessible staging nodes. Only after residual repair requirements and post-restoration travel conditions are revealed are staged materials allocated under node-level material balance---supplemented at most by a capped, penalized external emergency repair contingency---to restore damaged links and enable follow-up relief delivery.

To model uncertainty across this staged response without assuming fine-grained joint probabilities, we formulate the problem as a disaster-level robust stochastic optimization (RSO) model \citep{BertsimasSim2004,BenTalElGhaouiNemirovski2009,ElTonbariNemhauserToriello2024,YuChenZhuMaPeng2025}. Coarse disaster-severity levels carry fixed or interval probabilities, while conditional uncertainty within each level unfolds in two chronological stages over finite discrete scenario sets: severity--disruption scenarios observed prior to pre-restoration dispatch fix demand, initial road availability, and pre-restoration travel-time-related costs, and conditional restoration scenarios revealed after staging govern residual repair requirements and follow-up travel conditions. Because preparedness precedes the disaster, pre-restoration dispatch and staging adapt to the observed disruption, and follow-up service must remain protected against subsequent restoration uncertainty, the resulting formulation is nested in time. We solve it with an exact nested decomposition algorithm that iteratively refines a restricted master, executes complete inner separation over conditional restoration scenario sets, and guarantees optimality through complete evaluation over the finite disruption scenario set \citep{Benders1962,LaporteLouveaux1993,ZengZhao2013,AvishanElyasiYanikogluEkiciOzener2023}.

Our contributions are threefold:
\begin{enumerate}[label=\textbf{\arabic*.}]
    \item \emph{Joint optimization of staged road restoration and relief transportation.} We formulate a disaster-level RSO model that integrates pre-disaster preparedness, pre-restoration relief, repair-material staging, road restoration, and follow-up service within a single causal framework. Node-level repair-material balance guarantees that each staged unit is allocated to at most one link and that restored road capacity becomes usable only after repair requirements are satisfied.
    \item \emph{Exact nested decomposition aligned with the response chronology.} We design a nested column-and-constraint generation algorithm that separates disaster-level road disruptions from post-revelation restoration recourse. By activating violated restoration blocks with equivalent scenario-pair-specific dual-cut representations within a restricted master, the algorithm avoids upfront enumeration while ensuring optimality through complete scenario-set evaluation.
    \item \emph{Out-of-sample resilience and managerial insights.} Computational experiments demonstrate that relaxing restoration chronology or material conservation yields artificially low costs only through physically invalid plans. Across worsening disaster conditions and diverse network cases, the proposed design sustains critical service, lowers tail recourse costs, and slows service degradation relative to deterministic and mean-severity baselines at a markedly lower preparedness cost than a pooled robust policy, while sensitivity analyses quantify key trade-offs among contingency repair caps, aerial bypass, repair ambiguity, and severity-probability support.
\end{enumerate}

The remainder of this paper is organized as follows. Section~\ref{sec:lit} reviews the related literature and defines the research gap. Section~\ref{sec:model} presents the problem setting, modeling assumptions, consolidated notation, and three-layer disaster-level RSO formulation. Section~\ref{sec:algorithm} develops the model analysis and exact nested decomposition algorithm. Section~\ref{sec:experiments} reports the computational experiments, structural diagnostics, sensitivity analyses, and managerial insights. Section~\ref{sec:conclusion} concludes the paper and outlines future research directions. Technical proofs, block matrix details, calibration sources, and extended evaluation tables are consolidated in \ref{app:proofs} and \ref{app:supplements}.

\section{Literature Review}
\label{sec:lit}

This section reviews three closely related streams: disaster transportation resilience and relief accessibility (Section~\ref{subsec:lit_resilience_access}), road network restoration and lifeline recovery (Section~\ref{subsec:lit_restoration_recovery}), and robust and stochastic planning for disrupted transportation systems (Section~\ref{subsec:lit_robust_decomposition}), followed by a synthesis of the research gap (Section~\ref{subsec:research_gap}).

\subsection{Disaster transportation resilience and relief accessibility}
\label{subsec:lit_resilience_access}

Transportation systems play a critical role in disaster operations management because relief access, evacuation movement, staging, and service recovery all depend on surviving network capacity \citep{AltayGreen2006,GalindoBatta2013}. Recent urban emergency-response models demonstrate that hazard-induced link failures, congested staging hubs, and uncertain covariate-driven demand surges interact closely to degrade service accessibility and response speed \citep{ZhangMenglingZhangYanziJiaoWang2023,BayramYaman2024}. Evaluating disaster impacts strictly through static link failures therefore misses how network bottlenecks and resource staging govern actual relief reach.

Humanitarian logistics studies provide the preparedness and service-allocation foundation for this setting. Early formulations demonstrated the value of pre-disaster stockpiling, reliable facility placement, and risk-aware network design \citep{RawlsTurnquist2010,SalmeronApte2010,Noyan2012}. Subsequent work integrated facility location, inventory prepositioning, demand uncertainty, and post-disaster distribution across multi-period and multi-resource settings \citep{RodriguezEspindolaAlboresBrewster2018,LiuKanglinZhangHengliangZhangZhihai2021,ShehadehTucker2022,QiYangCheng2023,YangYinWangIgnatiusChengDhamotharan2023,ZhangJiaZhuHeAdulyasak2023}. Recent distributionally robust formulations further address collaborative response networks, secondary disasters, and incomplete empirical distributions \citep{LiLiu2023,WangYangYangGao2023,CheLiFChuCChu2024,ElTonbariNemhauserToriello2024,WangDuoYangYuenYangDong2024}. Across these preparedness and location--inventory streams, however, road recovery is typically treated as an exogenous network state or an aggregate recourse effect rather than a physical process governing when lost capacity becomes usable again.

\subsection{Road network restoration and lifeline recovery}
\label{subsec:lit_restoration_recovery}

Road restoration and lifeline recovery studies recognize that damaged infrastructure cannot remain a passive background condition. Integrated relief-distribution and road-repair formulations show that restoration decisions directly reshape downstream accessibility and service outcomes \citep{GarciaAlvizGalindoArellanaYiePinedo2021,SanciDaskin2021,KunduSheuKuo2022}. Addressing evolving post-disaster information, \citet{AkbariShiriSalman2021} develop an online optimization framework for sequential road clearing and restoration when link damage states unfold dynamically, while recent studies advance branch-and-price crew scheduling, two-stage recoverable robust restoration, and critical societal lifeline prioritization \citep{MorenoMunariAlem2024,YinXuWangYuCheng2024,ShahverdiMillerHooksIsaac2025}. Yet these formulations typically represent restoration via a repair schedule, a binary recovery indicator, or an exogenous capacity update, leaving unresolved the physical resource chain through which repair materials reach accessible staging nodes, obey node-level material balance, and generate usable follow-up road capacity.

When ground links fail, multimodal and aerial support provides a complementary delivery channel. Foundational truck--drone coordination studies \citep{MurrayChu2015,AgatzBoumanSchmidt2018} have been extended in humanitarian contexts to robust truck--drone routing, risk-averse drone-supported facility location, and integrated network design \citep{YinYangYuWangCheng2023,JinNgZhangLiuZhangXu2024,XinWangZhang2025,MostajabdavehSalmanGutjahr2025}. More recently, \citet{VanSteenbergenVanHeeswijkMes2025} formulate a stochastic dynamic post-disaster inventory allocation problem coordinating trucks and unmanned aerial vehicles under unfolding demand, and \citet{PengWangYinCheng2025} investigate dynamic collaborative truck--drone routing during emergency response. While those execution-level studies focus on fine-grained vehicle routing and dynamic sortie coordination, our tactical framework models aerial support as a direct depot-to-demand bypass capacity so that strategic attention remains centered on staged road-network recovery and multi-corridor ground throughput.

\subsection{Robust and stochastic planning for disrupted transportation systems}
\label{subsec:lit_robust_decomposition}

Effective disaster planning requires uncertainty representations that are both protective and interpretable. Stochastic programming, robust optimization, and distributionally robust optimization provide the standard foundation \citep{BertsimasSim2004,BenTalElGhaouiNemirovski2009}, and recent humanitarian studies adopt robust chance-constrained, multi-period, or hybrid risk-averse distributionally robust structures to hedge against disrupted demand, road damage, secondary hazards, and probability ambiguity \citep{LiuKanglinZhangHengliangZhangZhihai2021,YangYinWangIgnatiusChengDhamotharan2023,ZhangJiaZhuHeAdulyasak2023,LiLiu2023,CheLiFChuCChu2024,ElTonbariNemhauserToriello2024,WangDuoYangYuenYangDong2024,YuChenZhuMaPeng2025}. Building on this hybrid perspective, our disaster-level RSO formulation confines probability information to interpretable severity classes while evaluating within-level road availability, travel-time degradation, and repair requirements over finite scenario sets aligned with the response timeline.

Because preparedness, pre-restoration response, and post-restoration service form a temporally nested structure, exact solution requires tailored decomposition. Classical Benders decomposition, generalized Benders decomposition, integer \(L\)-shaped methods, and column-and-constraint generation separate strategic first-stage decisions from operational recourse \citep{Benders1962,Geoffrion1972,LaporteLouveaux1993,ZengZhao2013}, and recent disaster studies pair them with valid inequalities and specialized recourse separation \citep{AvishanElyasiYanikogluEkiciOzener2023,MorenoMunariAlem2024,MostajabdavehSalmanGutjahr2025}. For the discrete-support RSO structure studied here, valid bounds are obtained through final restricted-master solves, exhaustive inner separation, and complete evaluation over the finite disruption scenario set.

\subsection{Research gap}
\label{subsec:research_gap}

Although the studies reviewed above establish strong foundations across relief prepositioning, road recovery, uncertainty modeling, and exact decomposition, three links of the restoration chain remain disconnected. First, disrupted-network relief and urban emergency-response studies \citep{LiuKanglinZhangHengliangZhangZhihai2021,ZhangMenglingZhangYanziJiaoWang2023,BayramYaman2024,WangDuoYangYuenYangDong2024} prescribe preparedness, evacuation staging, or distribution on damaged networks, but treat capacity recovery as an external state rather than an outcome of staged repair flows. Second, road restoration models capture network recovery \citep{AkbariShiriSalman2021,GarciaAlvizGalindoArellanaYiePinedo2021,SanciDaskin2021,MorenoMunariAlem2024} but rarely enforce staging-node repair-material flow and exclusive node-to-arc allocation to prevent double counting across links. Third, robust and distributionally robust relief formulations protect against demand, access, or travel-time uncertainty, yet seldom explain how staged repair resources physically generate restored capacity for follow-up service under a disaster-level information sequence.

\begin{table}[!t]
\centering
\begin{spacing}{1.0}
\scriptsize
\caption{Positioning relative to closely related studies.}
\label{tab:litgap}
\setlength{\tabcolsep}{0pt}
\renewcommand{\arraystretch}{1.04}
\begin{threeparttable}
\begin{tabularx}{\textwidth}{@{}l@{\hspace{6.5pt}}X@{\hspace{6.5pt}}CCC@{\hspace{5.5pt}}CCCC@{\hspace{5.5pt}}CCC@{\hspace{5.5pt}}CCC@{}}
\toprule
\multirow{3}{*}{Study}
& \multirow{3}{*}{Stream}
& \multicolumn{3}{@{}c@{}}{\multirow{2}{*}{Preparedness}}
& \multicolumn{4}{@{}c@{}}{\makecell[c]{Disruption \&\\[-1pt]restoration}}
& \multicolumn{3}{@{}c@{}}{\makecell[c]{Relief\\[-1pt]operations}}
& \multicolumn{3}{@{}c@{}}{\makecell[c]{Uncertainty\\[-1pt]\& solution}} \\
\cmidrule{3-5}
\cmidrule{6-9}
\cmidrule{10-12}
\cmidrule{13-15}
& & FL & US & RP & ND & RR & CS & MC & MW & AB & VR & SD & RW & CD \\
\midrule
\citet{RawlsTurnquist2010}
& Stochastic prepositioning
& \ck & \ck &  & \ck &  &  &  &  &  &  & \ck &  &  \\
\citet{SalmeronApte2010}
& Reliable preparedness
& \ck &  & \ck &  &  &  &  &  &  &  & \ck &  &  \\
\citet{Noyan2012}
& Risk-averse inventory
& \ck & \ck &  &  &  &  &  &  &  &  & \ck &  &  \\
\citet{ShehadehTucker2022}
& DRO prepositioning
& \ck & \ck &  &  &  &  &  &  &  &  & \ck & \ck & \ck \\
\citet{QiYangCheng2023}
& Robust location--inventory
& \ck & \ck &  &  &  &  &  &  &  &  &  & \ck & \ck \\
\citet{ZhangJiaZhuHeAdulyasak2023}
& DRO relief network design
& \ck &  &  & \ck &  &  &  &  &  &  & \ck & \ck & \ck \\
\citet{WangYangYangGao2023}
& Disrupted-network routing
&  &  &  & \ck &  &  &  & \ck &  & \ck & \ck & \ck &  \\
\citet{CheLiFChuCChu2024}
& DRO supply prepositioning
& \ck & \ck &  & \ck &  &  &  &  &  &  & \ck & \ck & \ck \\
\citet{ElTonbariNemhauserToriello2024}
& Wasserstein DRO relief
& \ck &  &  & \ck &  &  &  &  &  &  & \ck & \ck & \ck \\
\citet{GarciaAlvizGalindoArellanaYiePinedo2021}
& Relief and road restoration
&  &  &  & \ck & \ck & \ck &  & \ck &  &  &  &  &  \\
\citet{SanciDaskin2021}
& Restoration-aware location
& \ck &  & \ck & \ck & \ck &  &  & \ck &  &  & \ck &  & \ck \\
\citet{MorenoMunariAlem2024}
& Road-restoration scheduling
&  &  &  & \ck & \ck & \ck &  &  &  & \ck &  &  & \ck \\
\citet{YinXuWangYuCheng2024}
& Recoverable robust response
&  &  &  & \ck & \ck &  &  & \ck &  &  &  & \ck & \ck \\
\citet{ShahverdiMillerHooksIsaac2025}
& Lifeline recovery planning
&  &  & \ck & \ck & \ck & \ck &  & \ck &  &  &  &  & \ck \\
\citet{YinYangYuWangCheng2023}
& Ground--aerial relief routing
&  &  &  & \ck &  &  &  &  & \ck & \ck &  & \ck &  \\
\citet{JinNgZhangLiuZhangXu2024}
& Drone-supported location
& \ck &  &  & \ck &  &  &  &  & \ck &  & \ck & \ck &  \\
\citet{XinWangZhang2025}
& Truck--drone network design
& \ck &  &  & \ck &  &  &  &  & \ck &  & \ck & \ck &  \\
\citet{AvishanElyasiYanikogluEkiciOzener2023}
& Adjustable robust relief
&  &  &  & \ck &  &  &  & \ck &  &  &  & \ck & \ck \\
\citet{MostajabdavehSalmanGutjahr2025}
& Last-mile relief routing
&  &  &  & \ck &  &  &  &  & \ck & \ck &  &  & \ck \\
\midrule
\textbf{This study}
& \textbf{Staged restoration \& relief}
& \ck &  & \ck & \ck & \ck &  & \ck & \ck & \ck &  & \ck & \ck & \ck \\
\bottomrule
\end{tabularx}
\vspace{0.35em}
\begin{tablenotes}[flushleft]
\scriptsize
\item[] \textit{Notes.} FL = facility location and relief stockpiling; US = unused-supply holding or salvage accounting; RP = pre-disaster repair-resource readiness; ND = network disruption and capacity degradation; RR = post-disaster road or lifeline restoration; CS = repair-crew scheduling; MC = staged repair-material flow and node-level material balance; MW = two-stage pre- and post-restoration relief delivery; AB = aerial or multimodal bypass/support; VR = tour-level vehicle or drone routing; SD = scenario or severity probability distribution; RW = robust or worst-case realization protection; CD = exact Benders or C\&CG decomposition. \(\checkmark\) indicates that the feature is explicitly modeled.
\end{tablenotes}
\end{threeparttable}
\end{spacing}
\end{table}

The critical gap is therefore not road restoration in isolation, but the absence of a causal optimization model that jointly decides where scarce repair material is staged, which damaged roads it restores under node-level material balance, and how much follow-up relief service the recovered capacity supports---coupled with a decomposition method bounding recourse over both observed disruptions and post-revelation repair requirements. While several related studies elaborate execution-level features such as unused-supply holding or salvage, repair-crew scheduling, or tour-level routing, none integrates repair-resource readiness, staged repair-material flow with node-level material balance, two-stage relief operations, and exact disaster-level robust stochastic decomposition within a single tactical framework. Table~\ref{tab:litgap} positions our study against closely related works across preparedness, disruption and restoration, relief operations, and uncertainty and solution methodology.

\section{Problem and Model Formulation}
\label{sec:model}

\subsection{Problem setting, assumptions, and notation}
\label{subsec:problem_description}

We study a tactical disaster-resilient relief transportation problem on a disrupted directed road network \(G=(V,A)\) that coordinates pre-disaster inventory prepositioning, immediate post-disaster dispatch and repair-material staging, and post-restoration follow-up delivery. The network comprises candidate depots, affected demand nodes, and intermediate transshipment or repair-staging nodes. Following a disaster, key road links---such as bridges, gateway passages, or arterial stretches---may lose usable capacity, and selected critical links can be partially restored during the response horizon using repair material supplied from nearby reachable staging nodes.

Crucially, ground movement is modeled on an arc-flow network rather than as direct depot--demand links \citep{RawlsTurnquist2010,GarciaAlvizGalindoArellanaYiePinedo2021,SanciDaskin2021}. Each arc is a physical road segment between two junctions, so relief supplies and repair materials move as conserved multicommodity flows whose routes emerge through flow balance rather than path enumeration or vehicle routing, with direct aerial bypass as the sole non-road supplement \citep{MurrayChu2015,AgatzBoumanSchmidt2018,JinNgZhangLiuZhangXu2024,XinWangZhang2025}. Because ground relief traverses shared corridors, restoring one damaged bridge or gateway bottleneck can simultaneously reopen shorter or higher-capacity routes for multiple depot--demand pairs; this network-wide spillover requires planning road restoration jointly with relief distribution.

\begin{figure}[!t]
\centering
\includegraphics[width=\textwidth]{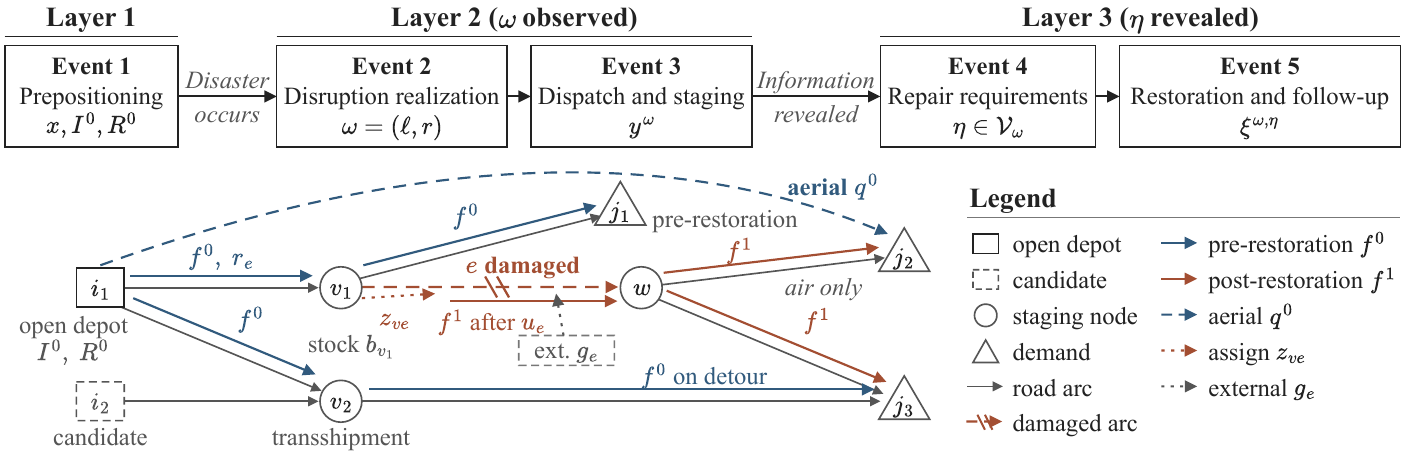}
\caption{Decision sequence and relief operations on a disrupted road network.}
\label{fig:framework}
\end{figure}

Figure~\ref{fig:framework} illustrates how the response unfolds across three causal decision layers separated by two information updates, \(x \to \omega \to y^\omega \to \eta \to \xi^{\omega,\eta}\). In the upper timeline, Layer~1 (\emph{Event~1: Prepositioning}, \((x,I^0,R^0)\), abbreviated \(x\)) opens depots and prepositions relief supplies and repair material before the disaster. Once the disaster strikes, a severity--disruption scenario is observed (\emph{Event~2: Disruption realization}, \(\omega=(\ell,r)\)), and Layer~2 (\emph{Event~3: Dispatch and staging}, \(y^\omega\)) dispatches pre-restoration relief over surviving roads and aerial bypass while staging repair material at reachable nodes. Field assessment then reveals residual repair requirements and post-restoration travel conditions (\emph{Event~4: Repair requirements}, \(\eta\in\mathcal V_\omega\)), after which Layer~3 (\emph{Event~5: Restoration and follow-up}, \(\xi^{\omega,\eta}\)) allocates conserved staged material---plus bounded, high-penalty external repair if needed---to restore damaged links and execute follow-up delivery, penalizing remaining unmet demand. On the illustrative network below, Layer~2 operations (blue) emanate from open depot \(i_1\) (leaving candidate \(i_2\) unopened): pre-restoration ground flows \(f^0\) reach \(j_1\) through \(v_1\) and serve \(j_3\) over a degraded detour via transshipment node \(v_2\), direct aerial bypass \(q^0\) supports road-isolated node \(j_2\), and repair-material flow \(r_e\) builds staged stock \(b_{v_1}\) at \(v_1\). Entering Layer~3 (brick red), staged material \(z_{ve}\)---supplemented at most by capped external input \(g_e\)---restores fraction \(u_e\) of damaged arc \(e\), reopening post-restoration ground flows \(f^1\) through \(w\) to serve both \(j_2\) and \(j_3\).

Separating pre-restoration dispatch and staging from restoration execution and follow-up delivery is essential: collapsing both post-disaster phases into one recourse stage would allow early vehicles to traverse restored capacity before repair material is transported and staged \citep{SanciDaskin2021,MorenoMunariAlem2024}. This separation also tracks two distinct humanitarian service goals---immediate pre-restoration access for priority demand and cumulative regional fulfillment once damaged corridors reopen.

\begin{table}[!t]
\centering
\begin{spacing}{1.0}
\scriptsize
\caption{Notation}
\label{tab:notation}
\setlength{\tabcolsep}{3.5pt}
\renewcommand{\arraystretch}{0.96}
\begin{tabularx}{\textwidth}{@{}>{\raggedright\arraybackslash}p{4.60cm}X@{}}
\toprule
\rowcolor{notationshade}[0pt][0pt]
\multicolumn{2}{@{}l@{}}{\textbf{Sets}} \\
\(G=(V,A)\) & Directed road network with node set \(V\) and road arc set \(A\) \\
\(I,\ J\subseteq V\) & Candidate depots (\(I\)), demand nodes (\(J\)), and staging/transshipment nodes \(V\setminus(I\cup J)\) \\
\(\mathcal K,\ \mathcal C\) & Relief item types (\(\mathcal K\)) and optional critical demand--item pairs (\(\mathcal C\subseteq J\times\mathcal K\)) \\
\(E_R\subseteq A\) & Set of restorable road arcs \\
\(R(e),\ \Delta(v)\) & Staging nodes for arc \(e\in E_R\), and arcs supported by \(v\): \(\Delta(v)=\{e\in E_R:v\in R(e)\}\) \\
\(\delta^+(v),\ \delta^-(v)\) & Outgoing and incoming road arcs incident to node \(v\in V\) \\
\(\mathcal L,\ \Pi,\ \Pi^0\) & Disaster-severity levels, interval probability ambiguity set, and singleton set \(\{\boldsymbol{\pi}^0\}\) \\
\(\mathcal R_\ell,\ \Omega,\ \Omega_\ell,\ \mathcal V_\omega\) & Level-\(\ell\) disruption set, finite scenario set \(\Omega=\{(\ell,r)\}\), subset \(\Omega_\ell\), and restoration sets \\
\(\mathcal U^R_\ell,\mathcal U^M_\omega;\,X,Y(x,\omega),\Xi(x,\omega,\eta,y)\) & Budgeted uncertainty sets, and feasible decision sets for Layers~1, 2, and~3 \\
\addlinespace[1.5pt]
\rowcolor{notationshade}[0pt][0pt]
\multicolumn{2}{@{}l@{}}{\textbf{Parameters}} \\
\(F_i,\ K_i\) & Fixed opening cost and total storage capacity of candidate depot \(i\in I\) \\
\(c_{ip}^{\mathrm{inv}},\ c_i^{\mathrm{rep}}\) & Unit prepositioning costs of relief item \(p\) and repair material at depot \(i\) \\
\(\pi^0_\ell,\ \pi^{\mathrm{lo}}_\ell,\ \pi^{\mathrm{up}}_\ell\) & Fixed planning probability and lower/upper probability bounds for level \(\ell\in\mathcal L\) \\
\(\bar d^\ell_{jp},\ \hat d^\ell_{jp},\ d_{jp}(\omega),\ \underline\beta_{jp}\) & Baseline demand, max deviation, realized demand, and critical pre-restoration floor \\
\(\bar a^\ell_e,\ \hat a^\ell_e,\ a_e(\omega)\) & Baseline initial road availability, max reduction amplitude, and realized availability \\
\(\bar\tau^{0,\ell}_e,\hat\tau^{0,\ell}_e,\tau^{0,\ell r}_e;\,\bar\tau^{1,\omega}_e,\hat\tau^{1,\omega}_e,\tau^{1,\omega\eta}_e\) & Baseline, max deviation, and realized travel-time multipliers in Layers~2 and~3 \\
\(\bar m^\omega_e,\ \hat m^\omega_e,\ m_e(\omega,\eta)\) & Baseline residual repair requirement, max deviation amplitude, and realized requirement \\
\(z^{d,r}_{jp},z^{a,r}_e,z^{\tau,0,r}_e;\,z^{\tau,1,\eta}_e,z^{m,\eta}_e\) & Normalized \([0,1]\) deviation components in disruption (\(r\)) and restoration (\(\eta\)) scenarios \\
\(\Gamma^d_\ell,\Gamma^a_\ell,\Gamma^{\tau,0}_\ell;\,\Gamma^{\tau,1}_\omega,\Gamma^m_\omega\) & Uncertainty budgets for disruption set \(\mathcal U^R_\ell\) and restoration set \(\mathcal U^M_\omega\) \\
\(Q_e^0,\ \Delta_e\) & Pre-restoration throughput of arc \(e\) (at unit availability) and gain per unit restoration \\
\(\bar c^0_{ep},\bar c^1_{ep};\,c_{ep}^{0,\omega},c_{ep}^{1,\omega,\eta}\) & Baseline and travel-time-adjusted unit truck transport costs of item \(p\) on arc \(e\) \\
\(c_e^r,\ \kappa_e,\ \rho_e,\ \varrho_{jp}\) & Unit costs of repair transport, restoration effort, external emergency repair, and shortage \\
\(\bar g_e,\ \chi_e,\ m_e^{\max}\) & External repair cap \(\bar g_e=\chi_e m_e^{\max}\), cap ratio, and \(m_e^{\max}=\bar m_e^0+\alpha_e+\hat m_e\) \\
\(Q_{ij}^{\mathrm{dr},0},Q_{ij}^{\mathrm{dr},1};\,c_{ijp}^{\mathrm{dr},0},c_{ijp}^{\mathrm{dr},1}\) & Per-layer direct aerial-bypass capacities and unit costs from depot \(i\) to node \(j\) \\
\addlinespace[1.5pt]
\rowcolor{notationshade}[0pt][0pt]
\multicolumn{2}{@{}l@{}}{\textbf{First-layer decision variables}} \\
\(x_i\in\{0,1\}\) & Binary variable equal to \(1\) if candidate depot \(i\in I\) is opened, and \(0\) otherwise \\
\(I_{ip}^0,\ R_i^0\ge 0\) & Relief inventory of item \(p\) and repair-material inventory prepositioned at depot \(i\) \\
\addlinespace[1.5pt]
\rowcolor{notationshade}[0pt][0pt]
\multicolumn{2}{@{}l@{}}{\textbf{Recourse, epigraph, and dual variables}} \\
\(f_{ep}^{0,\omega},\ f_{ep}^{1,\omega,\eta}\ge 0\) & Truck flows of item \(p\) on arc \(e\in A\) in Layer~2 (pre-restoration) and Layer~3 (post-restoration) \\
\(q_{ijp}^{0,\omega},\ q_{ijp}^{1,\omega,\eta}\ge 0\) & Direct aerial-bypass flows of item \(p\) from depot \(i\) to node \(j\) in Layers~2 and~3 \\
\(r_e^\omega\ge 0\) & Layer~2 truck flow of repair material on arc \(e\in A\) (subscript distinguishes it from index \(r\)) \\
\(b_v^\omega,\ \sigma_i^\omega\ge 0\) & Repair material staged at node \(v\in V\) in Layer~2, and material released from depot \(i\in I\) \\
\(u_e^{\omega,\eta}\in[0,1]\) & Restoration fraction achieved on restorable arc \(e\in E_R\) in Layer~3 \\
\(z_{ve}^{\omega,\eta},\ g_e^{\omega,\eta}\ge 0\) & Staged material assigned from node \(v\in R(e)\) to arc \(e\), and external repair input (\(\le\bar g_e\)) \\
\(s_{jp}^{\omega,\eta}\ge 0\) & Final unmet demand (shortage) of relief item \(p\) at demand node \(j\) \\
\(\theta_\ell,\varphi_\omega;\,\chi,\mu^+_\ell,\mu^-_\ell\) & Level-\(\ell\) and scenario-\(\omega\) worst-case epigraph variables, and probability-dual variables \\
\bottomrule
\end{tabularx}
\end{spacing}
\end{table}

The formulation rests on five core modeling assumptions:
\begin{enumerate}[label=\textbf{A\arabic*.}]
    \item \emph{Network structure and arc-based multicommodity flow routing.} Node roles, restorable links, and staging-to-arc supports are known prior to planning. Relief and repair flows obey node conservation (including transshipment and through-traffic at demand nodes), determining routes by flow balance rather than fixed paths.
    \item \emph{Causal restoration chronology.} Pre-restoration relief delivery and repair-material staging are strictly restricted to surviving post-disaster road capacity; restored capacity on damaged links becomes available for follow-up delivery only after repair material reaches staging nodes and satisfies the revealed repair requirements.
    \item \emph{Finite discrete scenario support.} Planning uncertainty is characterized by disaster-severity probabilities (either fixed point estimates or interval ambiguity bounds) together with finite discrete disruption and conditional restoration scenario sets constructed from budgeted uncertainty sets; optimization and exact evaluation apply strictly over these finite sets.
    \item \emph{Pre-committed stock, node-level material balance, and bounded contingency repair.} Relief and repair-material inventories are committed pre-disaster with no routine replenishment during the response horizon. Staged repair material obeys node-level allocation balance so that each unit supports at most one damaged link, while external emergency repair is strictly capped and penalized above routine prepositioning and transport costs so that it serves strictly as a fallback.
    \item \emph{Tactical multimodal abstraction.} Ground transport uses phase-aggregated arc flows, and direct depot-to-demand aerial bypass is the sole non-road channel, abstracting from operational vehicle routing, repair-crew scheduling, and sortie synchronization.
\end{enumerate}
Table~\ref{tab:notation} consolidates the complete sets, parameters, and decision variables of the optimization model; auxiliary algorithmic symbols are defined locally upon first use in Section~\ref{sec:algorithm}.

\subsection{Disaster-level uncertainty and finite scenario sets}
\label{subsec:rso_uncertainty}

The model adopts a disaster-level robust stochastic representation aligned with the response timeline: coarse disaster-severity classes carry probability information, while conditional disruptions and post-revelation restoration states are protected over finite scenario sets \citep{YuChenZhuMaPeng2025}. Let \(\mathcal L\) denote the set of severity levels (Light, Moderate, Severe, and Extreme in the computational study, serving as planning categories rather than fitted event-frequency classes). For each \(\ell\in\mathcal L\), let \(\mathcal R_\ell\) denote the finite level-specific disruption scenario set, so each severity--disruption scenario is a pair \(\omega=(\ell,r)\). The resulting discrete scenario sets and severity-level probability sets (singleton \(\Pi^0\) with fixed probabilities \(\pi^0_\ell\), or interval ambiguity set \(\Pi\) with bounds \(\pi^{\mathrm{lo}}_\ell,\pi^{\mathrm{up}}_\ell\)) are defined by
\begin{subequations}
\begin{align}
\omega &= (\ell,r),\qquad \Omega_\ell = \{(\ell,r): r\in\mathcal R_\ell\}, && \forall \ell\in\mathcal L,\ r\in\mathcal R_\ell, \label{eq:omega_pair}\\
\Omega &= \{(\ell,r):\ell\in\mathcal L,\ r\in\mathcal R_\ell\}, \label{eq:Omega}\\
\Pi^{0} &= \{\boldsymbol{\pi}^0\}\quad\text{with }\sum_{\ell\in\mathcal L}\pi_\ell^0=1, \label{eq:prob_single}\\
\Pi &= \Bigl\{\boldsymbol{\pi}\in\R_+^{|\mathcal L|}: \sum_{\ell\in\mathcal L}\pi_\ell=1,\ \pi^{\mathrm{lo}}_\ell\le \pi_\ell\le \pi^{\mathrm{up}}_\ell,\ \forall \ell\in\mathcal L\Bigr\}. \label{eq:prob_interval}
\end{align}
\end{subequations}
The interval ambiguity set \eqref{eq:prob_interval} accommodates planning environments where decision-makers can rank severity tiers and specify plausible probability bands without committing to a single point estimate.

Before Layer~2 dispatch, the level-specific disruption scenario set \(\mathcal R_\ell\) is constructed from an ambient budgeted disruption uncertainty set \(\mathcal U^R_\ell\) over normalized deviation vectors \(\zeta^R_\ell=(z^d,z^a,z^{\tau,0})\) with level-specific budgets \(\Gamma^d_\ell,\Gamma^a_\ell,\Gamma^{\tau,0}_\ell\). For each \(r\in\mathcal R_\ell\subseteq\mathcal U^R_\ell\) (with \(\omega=(\ell,r)\)), the uncertainty set and Layer~2 observable parameter mappings are
\begin{subequations}
\begin{align}
\mathcal U^R_\ell &=
\left\{
\zeta^R_\ell:
\begin{array}{l}
0\le z^d_{jp}\le 1,\quad 0\le z^a_e\le 1,\quad 0\le z^{\tau,0}_e\le 1,\\[3.5pt]
\sum_{j\in J}\sum_{p\in\mathcal K}z^d_{jp}\le \Gamma^d_\ell,\quad
\sum_{e\in A}z^a_e\le \Gamma^a_\ell,\\[3.5pt]
\sum_{e\in A}z^{\tau,0}_e\le \Gamma^{\tau,0}_\ell
\end{array}
\right\}, && \forall \ell\in\mathcal L, \label{eq:URs}\\
d_{jp}(\omega) &= d^{\ell r}_{jp} = \bar d^\ell_{jp}+\hat d^\ell_{jp}z^{d,r}_{jp}, && \forall j\in J,\ p\in\mathcal K, \label{eq:d_lr}\\
a_e(\omega) &= a^{\ell r}_{e} = \max\{0,\bar a^\ell_e-\hat a^\ell_e z^{a,r}_e\}, && \forall e\in A, \label{eq:a_lr}\\
\tau^{0,\ell r}_{e} &= \bar\tau^{0,\ell}_e+\hat\tau^{0,\ell}_e z^{\tau,0,r}_e, && \forall e\in A, \label{eq:tau0_lr}\\
c^{0,\omega}_{ep} &= c^{0,\ell r}_{ep} = \bar c^0_{ep}\tau^{0,\ell r}_e, && \forall e\in A,\ p\in\mathcal K. \label{eq:c0_lr}
\end{align}
\end{subequations}
Mappings \eqref{eq:d_lr}--\eqref{eq:c0_lr} translate hazard-induced deviations into demand surges, initial road-capacity losses, and pre-restoration travel-time-adjusted truck costs, reflecting disrupted-network vulnerability structures in disaster logistics \citep{AkbariShiriSalman2021,GarciaAlvizGalindoArellanaYiePinedo2021,BayramYaman2024}. Physically, the uncertainty budgets \(\Gamma^d_\ell\), \(\Gamma^a_\ell\), and \(\Gamma^{\tau,0}_\ell\) restrict how many demand nodes or road segments can simultaneously experience worst-case surges, access losses, or travel delays within severity level \(\ell\), capturing concentrated regional stress without assuming that every link and node fails simultaneously \citep{BertsimasSim2004}. In practice, adjusting these budgets lets planners align corridor-level disruption footprints with regional hazard assessments while avoiding the excessive conservatism of full box uncertainty across the entire road network when extreme disruptions remain geographically localized.

Conditional on each severity--disruption scenario \(\omega=(\ell,r)\in\Omega\), post-revelation restoration scenarios are constructed from an ambient budgeted restoration uncertainty set \(\mathcal U^M_\omega\) over normalized vectors \(\eta_\omega=(z^{\tau,1},z^m)\) whose budgets \(\Gamma^{\tau,1}_\omega\) and \(\Gamma^m_\omega\) similarly cap the number of corridors facing simultaneous post-revelation travel-time degradation or escalated repair requirements. The resulting restoration uncertainty set, finite scenario set \(\mathcal V_\omega\), and Layer~3 mappings read
\begin{subequations}
\begin{align}
\mathcal U^M_\omega &=
\left\{
\eta_\omega:
\begin{array}{l}
0\le z^{\tau,1}_e\le 1,\quad 0\le z^m_e\le 1,\\
\sum_{e\in A}z^{\tau,1}_e\le \Gamma^{\tau,1}_\omega,\quad
\sum_{e\in E_R}z^m_e\le \Gamma^m_\omega
\end{array}
\right\}, && \forall \omega\in\Omega, \label{eq:UMomega}\\
\mathcal V_\omega &= \{\eta^1_\omega,\ldots,\eta^{V_\omega}_\omega\}\subseteq\mathcal U^M_\omega, && \forall \omega\in\Omega, \label{eq:Vomega}\\
\tau^{1,\omega\eta}_e &= \bar\tau^{1,\omega}_e+\hat\tau^{1,\omega}_e z^{\tau,1}_e, && \forall e\in A, \label{eq:tau1_omegaeta}\\
m_e(\omega,\eta) &= m^{\omega\eta}_e = \bar m^\omega_e+\hat m^\omega_e z^m_e, && \forall e\in E_R, \label{eq:m_omegaeta}\\
c^{1,\omega,\eta}_{ep} &= \bar c^1_{ep}\tau^{1,\omega\eta}_e, && \forall e\in A,\ p\in\mathcal K. \label{eq:c1_omegaeta}
\end{align}
\end{subequations}
Under Assumption~\textbf{A3}, optimization and evaluation apply strictly over the finite sets \(\mathcal R_\ell\) and \(\mathcal V_\omega\); because \(m_e(\omega,\eta)\) multiplies \(u_e\) in \eqref{eq:reqarc}, we do not claim continuous extreme-point equivalence over \(\mathcal U^R_\ell\) or \(\mathcal U^M_\omega\). Offline dominance screening removes redundant scenarios within each \(\Omega_\ell\) without altering \(Q_\omega(x)\) from Section~\ref{subsec:rso_formulation}.

\begin{proposition}
\label{prop:dominated_event}
Consider two disruption scenarios \(\omega_1=(\ell,r_1)\) and \(\omega_2=(\ell,r_2)\) within the same severity level \(\Omega_\ell\). Suppose that \(\omega_1\) imposes no lower demand, no higher surviving road availability, and no shorter pre-restoration travel times than \(\omega_2\), and that every restoration scenario \(\eta_2\in\mathcal V_{\omega_2}\) is dominated by some \(\eta_1\in\mathcal V_{\omega_1}\) with no shorter follow-up travel times and no smaller repair requirements:
\[
\begin{aligned}
&d^{\omega_1}_{jp}\ge d^{\omega_2}_{jp}\ (\forall j\in J,\,p\in\mathcal K),\qquad
a^{\omega_1}_e\le a^{\omega_2}_e,\qquad
\tau^{0,\omega_1}_e\ge \tau^{0,\omega_2}_e\ (\forall e\in A),\\
&\forall \eta_2\in\mathcal V_{\omega_2},\ \exists \eta_1\in\mathcal V_{\omega_1}:\quad
\tau^{1,\omega_1\eta_1}_e\ge\tau^{1,\omega_2\eta_2}_e\ (\forall e\in A),\quad
m^{\omega_1\eta_1}_e\ge m^{\omega_2\eta_2}_e\ (\forall e\in E_R).
\end{aligned}
\]
Then \(Q_{\omega_1}(x)\ge Q_{\omega_2}(x)\) for every feasible first-layer decision \(x\), so removing \(\omega_2\) from \(\Omega_\ell\) preserves the level-wise worst recourse value.
\end{proposition}
\begin{proof}
Fix any feasible \(x\). Under \(\omega_1\), demand is weakly higher, initial availability is weakly lower, and pre-restoration travel-time multipliers are weakly larger than under \(\omega_2\), so any Layer~2 decision feasible under \(\omega_1\) remains feasible under \(\omega_2\) (including any optional critical floor) at no higher Layer~2 cost. Moreover, each \(\eta_2\in\mathcal V_{\omega_2}\) is dominated by some \(\eta_1\in\mathcal V_{\omega_1}\) with no smaller travel-time multipliers or repair requirements; because all Layer~3 unit costs are nonnegative, Layer~3 optimal cost under \((\omega_1,\eta_1)\) is at least that under \((\omega_2,\eta_2)\) for any shared \((x,y)\). Maximizing over \(\mathcal V_\omega\) and minimizing over Layer~2 yields \(Q_{\omega_1}(x)\ge Q_{\omega_2}(x)\).
\end{proof}

\subsection{Three-layer operational formulations}
\label{subsec:preparedness_prerestoration}

We now formulate the operational cost and feasible region of each decision layer along the causal chronology of Figure~\ref{fig:framework}. Within Sections~\ref{subsubsec:layer2} and~\ref{subsubsec:layer3}, \(\omega\in\Omega\) and \(\eta\in\mathcal V_\omega\) denote a fixed disruption scenario and conditional restoration scenario, and scenario superscripts on Layer~2 and Layer~3 decision variables are suppressed for readability.

\subsubsection{Layer 1: Pre-disaster preparedness}
\label{subsubsec:layer1}

Before the disaster, the planner decides depot activation and joint prepositioning of relief supplies and repair material \citep{RawlsTurnquist2010,SalmeronApte2010,ShehadehTucker2022,QiYangCheng2023}. The Layer~1 preparedness cost and feasible region \(X\) are defined by
\begin{subequations}
\label{eq:Xdef}
\begin{align}
C_1(x,I^0,R^0)
&=
\sum_{i\in I}F_i x_i
+
\sum_{i\in I}\sum_{p\in \mathcal K} c_{ip}^{\mathrm{inv}}I_{ip}^0
+
\sum_{i\in I} c_i^{\mathrm{rep}}R_i^0,
\label{eq:C1_oper}\\
\text{s.t.}\quad
&\sum_{p\in \mathcal K} I_{ip}^0 + R_i^0 \le K_i x_i, && \forall i\in I, \label{eq:capdepot}\\
&x_i\in\{0,1\}, && \forall i\in I, \label{eq:xbin}\\
&I_{ip}^0\ge 0,\ R_i^0\ge 0, && \forall i\in I,\ p\in \mathcal K. \label{eq:invnonneg}
\end{align}
\end{subequations}
The objective function \eqref{eq:C1_oper} sums fixed depot-opening costs, relief-inventory prepositioning costs, and repair-material prepositioning costs. The capacity constraint \eqref{eq:capdepot} limits total stored relief and repair stock to the capacity of activated depots, while \eqref{eq:xbin}--\eqref{eq:invnonneg} specify binary activation and nonnegative inventories, defining \(X:=\{(x,I^0,R^0):\eqref{eq:capdepot}\text{--}\eqref{eq:invnonneg}\}\).

\subsubsection{Layer 2: Pre-restoration dispatch and repair-material staging}
\label{subsubsec:layer2}

After scenario \(\omega\) is observed, Layer~2 dispatches urgent relief and transports repair material to accessible staging nodes over the surviving road network \citep{GarciaAlvizGalindoArellanaYiePinedo2021,AvishanElyasiYanikogluEkiciOzener2023}, supported by direct aerial bypass \citep{YinYangYuWangCheng2023,JinNgZhangLiuZhangXu2024,XinWangZhang2025}. Letting \(\mathrm{in}_{vp}^0=\sum_{e\in\delta^-(v)}f_{ep}^0\) and \(\mathrm{out}_{vp}^0=\sum_{e\in\delta^+(v)}f_{ep}^0\) denote inbound and outbound Layer~2 truck flows of item \(p\) at node \(v\), the Layer~2 operating cost \(C_{2\omega}(y^\omega)\) and feasible region \(Y(x,\omega)\) over \(y=(f^0,q^0,r,b,\sigma)\) are given by
\begin{subequations}
\label{eq:Ydef}
\begin{align}
C_{2\omega}(f^0,q^0,r)
&=
\sum_{e\in A}\sum_{p\in \mathcal K} c_{ep}^{0,\omega} f_{ep}^{0}
+
\sum_{i\in I}\sum_{j\in J}\sum_{p\in \mathcal K} c_{ijp}^{\mathrm{dr},0}q_{ijp}^{0}
+
\sum_{e\in A} c_e^{r} r_e,
\label{eq:C2_oper}\\
\text{s.t.}\quad
&\sum_{p\in \mathcal K} f_{ep}^{0} + r_e \le Q_e^0 a_e(\omega), && \forall e\in A, \label{eq:cap0}\\
&\sum_{p\in \mathcal K} q_{ijp}^{0} \le Q_{ij}^{\mathrm{dr},0} x_i, && \forall i\in I,\ j\in J, \label{eq:dr0}\\
&\sum_{e\in\delta^+(i)} f_{ep}^{0} + \sum_{j\in J} q_{ijp}^{0} \le I_{ip}^0, && \forall i\in I,\ p\in \mathcal K, \label{eq:depot0}\\
&\mathrm{in}_{vp}^0 - \mathrm{out}_{vp}^0 = 0, && \forall v\in V\setminus(I\cup J),\ p\in \mathcal K, \label{eq:mid0}\\
&D_{jp}^{0} = \mathrm{in}_{jp}^{0} - \mathrm{out}_{jp}^{0} + \sum_{i\in I} q_{ijp}^{0}, && \forall j\in J,\ p\in \mathcal K, \label{eq:del0}\\
&D_{jp}^{0} \ge \underline\beta_{jp} d_{jp}(\omega), && \forall (j,p)\in\mc C \text{ (optional)}, \label{eq:firstwavefloor}\\
&\sum_{e\in\delta^-(v)} r_e - \sum_{e\in\delta^+(v)} r_e = b_v, && \forall v\in V\setminus I, \label{eq:stagebal1}\\
&\sum_{e\in\delta^-(i)} r_e - \sum_{e\in\delta^+(i)} r_e = b_i - \sigma_i, && \forall i\in I, \label{eq:stagebal2}\\
&0 \le \sigma_i \le R_i^0, && \forall i\in I, \label{eq:sigma}\\
&\mathrlap{f_{ep}^0,\ q_{ijp}^0,\ r_e,\ b_v \ge 0,\qquad \forall e\in A,\ i\in I,\ j\in J,\ v\in V,\ p\in\mathcal K.} \label{eq:l2nonneg}
\end{align}
\end{subequations}

The cost function \eqref{eq:C2_oper} aggregates travel-time-adjusted pre-restoration truck transport, direct aerial bypass, and repair-material transport. Constraint \eqref{eq:cap0} restricts combined relief and repair-material flows to surviving capacity \(Q_e^0 a_e(\omega)\) so post-restoration capacity cannot be used early, while \eqref{eq:dr0} limits direct aerial bypass to open depots without sortie scheduling. Constraints \eqref{eq:depot0}--\eqref{eq:mid0} cap depot releases and maintain transshipment conservation; \eqref{eq:del0} defines net pre-restoration arrivals \(D_{jp}^{0}\), and optional constraint \eqref{eq:firstwavefloor} enforces a hard immediate-response floor for critical items while preserving linearity.

Unlike models that credit repair input directly at damaged arcs, \eqref{eq:stagebal1}--\eqref{eq:sigma} track physical repair-material movement over surviving roads: depot releases \(\sigma_i\le R_i^0\) travel as arc flows \(r_e\) and build staged inventories \(b_v\) that serve as the sole internal repair stocks for Layer~3. Together with \eqref{eq:l2nonneg}, constraints \eqref{eq:cap0}--\eqref{eq:l2nonneg} define \(Y(x,\omega)\).

\subsubsection{Layer 3: Road capacity restoration and follow-up service}
\label{subsubsec:layer3}

Once restoration scenario \(\eta\in\mathcal V_\omega\) reveals residual repair requirements \(m_e(\omega,\eta)\) and post-restoration travel conditions, Layer~3 executes road restoration and follow-up relief distribution \citep{GarciaAlvizGalindoArellanaYiePinedo2021,MorenoMunariAlem2024,ShahverdiMillerHooksIsaac2025}. Letting \(\mathrm{in}_{vp}^1=\sum_{e\in\delta^-(v)}f_{ep}^1\) and \(\mathrm{out}_{vp}^1=\sum_{e\in\delta^+(v)}f_{ep}^1\) denote follow-up inbound and outbound truck flows, the Layer~3 operating cost over \(\xi=(u,z,g,f^1,q^1,s)\) is
\begin{equation}
C_{3\omega\eta}(\xi)
=
\sum_{e\in E_R}\kappa_e u_e
+
\sum_{e\in E_R}\rho_e g_e
+
\sum_{e\in A}\sum_{p\in \mathcal K} c_{ep}^{1,\omega,\eta} f_{ep}^{1}
+
\sum_{i\in I}\sum_{j\in J}\sum_{p\in \mathcal K} c_{ijp}^{\mathrm{dr},1}q_{ijp}^{1}
+
\sum_{j\in J}\sum_{p\in \mathcal K}\varrho_{jp}s_{jp}.
\label{eq:C3_oper}
\end{equation}
For fixed \((x,\omega,y^\omega,\eta)\), the Layer~3 recourse LP defining the value function \(\phi_\omega(x,y^\omega,\eta)\) and feasible set \(\Xi(x,\omega,\eta,y^\omega)\) is formulated as
\begin{subequations}
\label{eq:Zdef}
\begin{align}
\phi_\omega(x,y^\omega,\eta)
&:=
\min_{\xi}\; C_{3\omega\eta}(\xi) \label{eq:rso_phi}\\
\text{s.t.}\quad
&\sum_{e\in \Delta(v)} z_{ve} \le b_v, && \forall v\in V, \label{eq:nodecons}\\
&\sum_{v\in R(e)} z_{ve} + g_e \ge m_e(\omega,\eta) u_e, && \forall e\in E_R, \label{eq:reqarc}\\
&0 \le g_e \le \bar g_e, && \forall e\in E_R, \label{eq:gcap}\\
&0 \le u_e \le 1, && \forall e\in E_R, \label{eq:ubox}\\
&\sum_{p\in \mathcal K} f_{ep}^{1} \le Q_e^0 a_e(\omega) + \Delta_e u_e, && \forall e\in E_R, \label{eq:cap1rest}\\
&\sum_{p\in \mathcal K} f_{ep}^{1} \le Q_e^0 a_e(\omega), && \forall e\in A\setminus E_R, \label{eq:cap1norest}\\
&\sum_{p\in \mathcal K} q_{ijp}^{1} \le Q_{ij}^{\mathrm{dr},1} x_i, && \forall i\in I,\ j\in J, \label{eq:dr1}\\
&\mathrm{in}_{vp}^1 - \mathrm{out}_{vp}^1 = 0, && \forall v\in V\setminus(I\cup J),\ p\in \mathcal K, \label{eq:mid1}\\
&D_{jp}^{1} = \mathrm{in}_{jp}^{1} - \mathrm{out}_{jp}^{1} + \sum_{i\in I} q_{ijp}^{1}, && \forall j\in J,\ p\in \mathcal K, \label{eq:del1}\\
&\sum_{e\in\delta^+(i)} \bigl(f_{ep}^{0} + f_{ep}^{1}\bigr) + \sum_{j\in J} \bigl(q_{ijp}^{0} + q_{ijp}^{1}\bigr) \le I_{ip}^0, && \forall i\in I,\ p\in \mathcal K, \label{eq:depotcum}\\
&D_{jp}^{0} + D_{jp}^{1} + s_{jp} \ge d_{jp}(\omega), && \forall j\in J,\ p\in \mathcal K, \label{eq:shortage}\\
&\mathrlap{z_{ve},\ f_{ep}^1,\ q_{ijp}^1,\ s_{jp} \ge 0,\qquad \forall v\in R(e),\ e\in A,\ i\in I,\ j\in J,\ p\in\mathcal K.} \label{eq:l3nonneg}
\end{align}
\end{subequations}

The cost function \eqref{eq:C3_oper} combines restoration effort, penalized external repair, travel-time-adjusted follow-up truck transport, aerial bypass, and shortage penalties. In \eqref{eq:nodecons}--\eqref{eq:ubox}, node-level balance \eqref{eq:nodecons} prevents any staged unit \(b_v\) from being credited to multiple incident links, \eqref{eq:reqarc} meets each arc's repair demand \(m_e(\omega,\eta) u_e\) via assigned stock \(z_{ve}\) and external input \(g_e\), and \eqref{eq:ubox} bounds restoration on \([0,1]\). Importantly, \(g_e\) is not a free slack creating capacity without resources: it represents contracted external emergency engineering or cross-regional mutual-aid capacity outside prepositioned stock, so it does not consume \(r_e\), is hard-capped at \(\bar g_e=\chi_e m_e^{\max}\) in \eqref{eq:gcap}, and carries a penalty \(\rho_e\) far above combined prepositioning and transport costs as a last-resort fallback.

Once restoration is chosen, \eqref{eq:cap1rest}--\eqref{eq:cap1norest} release recovered capacity \(\Delta_e u_e\) exclusively to follow-up flows on restorable arcs while keeping other arcs at surviving capacity, and \eqref{eq:dr1}--\eqref{eq:del1} specify Layer~3 aerial bypass, transshipment balance, and post-restoration delivery \(D_{jp}^{1}\). Interstage coupling is closed by cumulative depot release \eqref{eq:depotcum} against \(I_{ip}^0\) and cumulative demand balance \eqref{eq:shortage}. Jointly, \eqref{eq:stagebal1}--\eqref{eq:sigma} and \eqref{eq:nodecons} imply systemwide conservation and exclusive allocation of staged repair material.

\begin{proposition}
\label{prop:onetime}
Under \eqref{eq:stagebal1}--\eqref{eq:sigma} and \eqref{eq:nodecons}, total staged repair material consumed across all restorable arcs cannot exceed the pre-disaster repair inventory released from depots:
\begin{equation}
\sum_{e\in E_R}\sum_{v\in R(e)} z_{ve}
\le
\sum_{v\in V} b_v
=
\sum_{i\in I} \sigma_i
\le
\sum_{i\in I} R_i^0.
\label{eq:onetime}
\end{equation}
Hence no staged unit can be counted more than once across different roads.
\end{proposition}
\begin{proof}
Summing \eqref{eq:nodecons} over all staging nodes yields
\[
\sum_{v\in V}\sum_{e\in\Delta(v)} z_{ve}
\le
\sum_{v\in V} b_v.
\]
Because each node--arc pair \((v,e)\) with \(v\in R(e)\) appears exactly once on the left-hand side, this gives the first inequality in \eqref{eq:onetime}. Next, summing the repair-material balance equations \eqref{eq:stagebal1} and \eqref{eq:stagebal2} across all nodes cancels every arc-flow term \(r_e\), yielding
\[
\sum_{v\in V} b_v
=
\sum_{i\in I}\sigma_i.
\]
Finally, applying the depot release limit \eqref{eq:sigma} gives \(\sum_{i\in I}\sigma_i\le\sum_{i\in I} R_i^0\), completing the proof.
\end{proof}

\subsection{Disaster-level RSO model and deterministic equivalent}
\label{subsec:rso_formulation}

Connecting the three operational layers across the finite scenario sets \(\Omega\) and \(\{\mathcal V_\omega\}_{\omega\in\Omega}\) defines the conditional worst-case Layer~3 recourse \(\Psi_\omega(x,y^\omega)\), the scenario-level robust recourse \(Q_\omega(x)\), and the level-wise worst-case recourse \(\Theta_\ell(x)\):
\begin{align}
\Psi_\omega(x,y^\omega)
&:=
\max_{\eta\in\mathcal V_\omega}\phi_\omega(x,y^\omega,\eta),
&& \forall \omega\in\Omega,
\label{eq:rso_extreme_reduction}\\
Q_\omega(x)
&:=
\min_{y\in Y(x,\omega)}
\bigl\{
C_{2\omega}(y)
+
\Psi_\omega(x,y)
\bigr\},
&& \forall \omega\in\Omega,
\label{eq:rso_Qomega}\\
\Theta_\ell(x)
&:=
\max_{r\in\mathcal R_\ell} Q_{(\ell,r)}(x),
&& \forall \ell\in\mathcal L.
\label{eq:ThetaK}
\end{align}
The complete disaster-level RSO model, denoted Problem~\(P_{\mathrm{RSO}}\), minimizes pre-disaster preparedness cost plus worst-case expected level-wise recourse over the probability ambiguity set \(\Pi\):
\begin{equation}
\min_{(x,I^0,R^0)\in X}
\Bigl\{
C_1(x,I^0,R^0)
+
\max_{\boldsymbol{\pi}\in\Pi}
\sum_{\ell\in\mathcal L}\pi_\ell\,\Theta_\ell(x)
\Bigr\}.
\label{eq:rso_main}
\end{equation}
In the singleton fixed-probability case \(\Pi=\Pi^0\), Problem~\(P_{\mathrm{RSO}}\) simplifies to
\begin{align}
&\min_{(x,I^0,R^0)\in X}
\Bigl\{
C_1(x,I^0,R^0)
+
\sum_{\ell\in\mathcal L}\pi^0_\ell\,\Theta_\ell(x)
\Bigr\}
\label{eq:rso_singleprob}\\
&\quad =
\min_{(x,I^0,R^0)\in X}\;
C_1(x,I^0,R^0)
+
\sum_{\ell\in\mathcal L}\pi^0_\ell
\max_{r\in\mathcal R_\ell}
\min_{y^{\ell r}\in Y(x,\ell,r)}
\Bigl[
C_{2,\ell r}(y^{\ell r})
+
\max_{\eta\in\mathcal V_{\ell r}}
\phi_{\ell r}(x,y^{\ell r},\eta)
\Bigr],
\label{eq:rso_nested}
\end{align}
which directly mirrors the causal decision and information sequence of Figure~\ref{fig:framework}. Because \(m_e(\omega,\eta)\) multiplies \(u_e\) in \eqref{eq:reqarc}, the Layer~3 constraint matrix depends on the scenario pair \((\omega,\eta)\), yielding the following structural properties.

\begin{remark}
\label{rem:pair_specific_lp}
For any fixed scenario pair \((\omega,\eta)\) with \(\eta\in\mathcal V_\omega\), the coefficients \(m_e(\omega,\eta)\) are fixed and problem \eqref{eq:Zdef} is an LP in \(\xi\) parameterized by \((\omega,\eta,x,y^\omega)\). Its dual feasible region is therefore specific to \((\omega,\eta)\) rather than shared across scenarios, and dual multipliers generate valid affine cuts only for the originating pair. Fixed-scenario strengthening inequalities are developed in Section~\ref{subsec:alg_enhancements} and proved in \ref{app:reformulation_proofs}.
\end{remark}

\begin{remark}
\label{rem:rso_wellposed}
For any \((x,I^0,R^0)\in X\) and \(\omega\in\Omega\), \(Q_\omega(x)\) is finite and attained (absent infeasible critical floors): zero dispatch and staging is feasible in \(Y(x,\omega)\), while zero restoration, zero follow-up flow, zero external repair, and \(s_{jp}=d_{jp}(\omega)\) is feasible in \(\Xi(x,\omega,\eta,y^\omega)\). Because capacities, external caps, stocks, and demands are finite and unit costs are nonnegative, each fixed-pair LP attains a finite optimum; finiteness of \(\mathcal V_\omega\) and compactness of \(\Pi\) ensure that Problem~\(P_{\mathrm{RSO}}\) is well defined.
\end{remark}

\begin{proposition}
\label{prop:rso_extreme}
For any fixed \((x,y^\omega)\), the worst-case Layer~3 recourse value \(\Psi_\omega(x,y^\omega)\) in \eqref{eq:rso_extreme_reduction} is attained and computed exactly by scanning the finite conditional restoration scenario set \(\mathcal V_\omega\).
\end{proposition}
\begin{proof}
Each \(\eta\in\mathcal V_\omega\) defines a Layer~3 LP with fixed coefficients whose optimum is finite and attained by Remark~\ref{rem:rso_wellposed}. Maximizing over the finite set \(\mathcal V_\omega\) therefore returns the exact worst-case restoration scenario (strictly over \(\mathcal V_\omega\), without claiming extreme-point sufficiency over \(\mathcal U^R_\ell\) or \(\mathcal U^M_\omega\)).
\end{proof}

Under interval ambiguity \eqref{eq:prob_interval}, dualizing the inner maximization over \(\boldsymbol{\pi}\in\Pi\) with dual variables \(\chi\in\R\) and \(\mu^+_\ell,\mu^-_\ell\ge 0\) (\(\ell\in\mathcal L\)) gives
\begin{equation}
\begin{aligned}
\max_{\boldsymbol{\pi}\in\Pi}\sum_{\ell\in\mathcal L}\pi_\ell\,\Theta_\ell
=
\min_{\chi,\mu^+,\mu^-}\Big\{
&\chi+(\boldsymbol{\pi}^{\mathrm{up}})^\top\boldsymbol{\mu}^+-(\boldsymbol{\pi}^{\mathrm{lo}})^\top\boldsymbol{\mu}^- : \\
&\chi+\mu^+_\ell-\mu^-_\ell\ge\Theta_\ell,\ \mu^+_\ell,\mu^-_\ell\ge 0,\ \ell\in\mathcal L
\Big\}.
\end{aligned}
\label{eq:probdual}
\end{equation}
Combining \eqref{eq:probdual} with exact finite-scenario evaluation \eqref{eq:rso_extreme_reduction} and epigraph variables \(\theta_\ell\) and \(\varphi_\omega\) yields the single-level deterministic equivalent of Problem~\(P_{\mathrm{RSO}}\):
\begin{subequations}
\label{eq:rso_DE}
\begin{align}
\min\quad
& C_1(x,I^0,R^0)+\chi
+\sum_{\ell\in\mathcal L}\pi^{\mathrm{up}}_\ell\mu^+_\ell
-\sum_{\ell\in\mathcal L}\pi^{\mathrm{lo}}_\ell\mu^-_\ell, \label{eq:rso_DE_obj}\\
\text{s.t.}\quad
& (x,I^0,R^0)\in X, \label{eq:rso_DE_X}\\
& \chi+\mu^+_\ell-\mu^-_\ell\ge\theta_\ell, && \forall \ell\in\mathcal L, \label{eq:rso_DE_prob}\\
& y^\omega\in Y(x,\omega), && \forall \omega=(\ell,r)\in\Omega, \label{eq:rso_DE_Y}\\
& \theta_\ell\ge C_{2\omega}(y^\omega)+\varphi_\omega, && \forall \omega=(\ell,r)\in\Omega, \label{eq:rso_DE_theta}\\
& \varphi_\omega\ge\phi_\omega(x,y^\omega,\eta), && \forall \omega\in\Omega,\ \eta\in\mathcal V_\omega, \label{eq:rso_DE_epi}\\
& \mu^+_\ell,\mu^-_\ell\ge 0, && \forall \ell\in\mathcal L. \label{eq:rso_DE_mu}
\end{align}
\end{subequations}
Derivations of the probability dual \eqref{eq:probdual}, the deterministic equivalent \eqref{eq:rso_DE}, and the dual-cut epigraph form of \eqref{eq:rso_DE_epi} appear in \ref{app:reformulation_proofs}. When \(\Pi=\Pi^0\) is a singleton, \eqref{eq:rso_DE_obj}, \eqref{eq:rso_DE_prob}, and \eqref{eq:rso_DE_mu} reduce to \(C_1(x,I^0,R^0)+\sum_{\ell\in\mathcal L}\pi^0_\ell\theta_\ell\). Rather than enumerating \eqref{eq:rso_DE_epi} upfront, Section~\ref{sec:algorithm} develops an exact nested decomposition that dynamically activates violated scenarios and blocks in a restricted master.

\begin{remark}
\label{rem:rso_ro}
Problem~\(P_{\mathrm{RSO}}\) bridges stochastic programming and pooled robust optimization through its severity structure. Collapsing \(\mathcal R_\ell\) and \(\mathcal V_\omega\) to nominal representatives reduces \eqref{eq:rso_main} to a disaster-level stochastic program (SP) weighted by severity probabilities; removing severity grouping and pooling all scenarios in \(\Omega\) under a single worst-case operator yields a pooled robust counterpart (Pooled RO). Both reductions serve as reference cases in Section~\ref{sec:experiments}.
\end{remark}

\section{Model Analysis and Nested Decomposition Approach}
\label{sec:algorithm}

\begin{figure}[!ht]
\centering
\includegraphics[width=\textwidth]{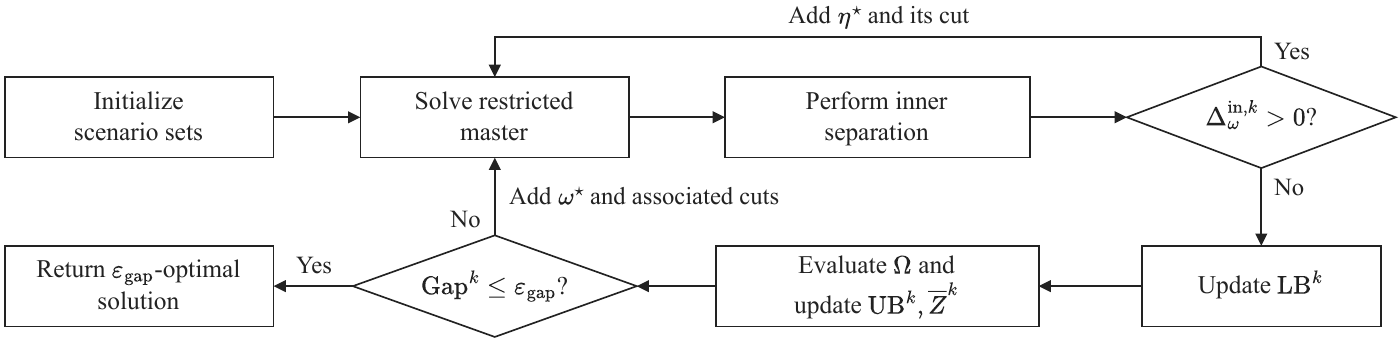}
\caption{Flowchart of the nested decomposition algorithm.}
\label{fig:algo}
\end{figure}

Although the deterministic equivalent \eqref{eq:rso_DE} is a single-level mixed-integer linear program, solving it directly requires expanding all \(|\Omega|\) Layer~2 dispatch-and-staging blocks and all \(\sum_{\omega\in\Omega}|\mathcal V_\omega|\) Layer~3 linear programs simultaneously. Moreover, a flat single-level scenario-pair expansion obscures the sequential information structure: because post-disaster uncertainty unfolds in two stages, all restoration scenarios \(\eta\in\mathcal V_\omega\) under a disruption \(\omega\) must share a common nonanticipative Layer~2 dispatch-and-staging decision \(y^\omega\), so flat C\&CG would either duplicate pre-restoration blocks across \(\eta\) or require explicit nonanticipativity constraints. Separating outer disruption scenarios \(\omega\in\Omega\) from conditional inner restoration scenarios \(\eta\in\mathcal V_\omega\) preserves this shared Layer~2 coupling while letting recourse decouple across \(\omega\) and \(\eta\) once \((x,I^0,R^0)\) and \(\theta_\ell\) are fixed. We accordingly develop an exact nested column-and-constraint generation (NCCG) algorithm. Figure~\ref{fig:algo} provides an overview of the nested decomposition workflow, while Sections~\ref{subsec:fixed_recourse_cuts}--\ref{subsec:alg_enhancements} present Layer~3 optimality cuts, restricted masters and separation, the integrated algorithm with finite convergence, and valid inequalities with acceleration strategies.

\subsection{Recourse properties and optimality cuts}
\label{subsec:fixed_recourse_cuts}

In the Layer~3 formulation \eqref{eq:Zdef}, shortage variables absorb unmet demand, setting \(u_e=0\) avoids mandatory restoration, and bounded external repair \(g_e\) ensures feasibility even when staged repair stocks are scarce.

\begin{proposition}
\label{prop:rcr}
For any \((x,I^0,R^0)\in X\), \(\omega\in\Omega\), \(\eta\in\mathcal V_\omega\), and \(y\in Y(x,\omega)\), the Layer~3 linear program \eqref{eq:Zdef} is feasible and attains a finite optimal value.
\end{proposition}
\begin{proof}
Setting \(u_e=z_{ve}=f_{ep}^1=q_{ijp}^1=g_e=0\) and setting \(s_{jp}\) to the nonnegative residual demand after Layer~2 delivery yields a feasible solution to \eqref{eq:Zdef}. Because all recourse variables, unit costs, and shortage penalties are nonnegative and capacities, stocks, and demands are finite (Remark~\ref{rem:rso_wellposed}), the objective is bounded below by zero and attains a finite optimum.
\end{proof}

By linear programming strong duality, the epigraph of the Layer~3 recourse value function over the feasible Layer~1 and Layer~2 region can therefore be characterized entirely by optimality cuts \citep{Benders1962,LaporteLouveaux1993}. Notice how first-layer decisions couple directly with post-restoration operations: depot activation \(x\) governs Layer~3 aerial-bypass capacity in \eqref{eq:dr1}, while prepositioned relief inventory \(I^0\) enters through cumulative depot release limits \eqref{eq:depotcum}. To write the Layer~3 linear program compactly for any fixed scenario pair \((\omega,\eta)\), we collect its unit costs in \(c_{3,\omega,\eta}\), its recourse technology matrix in \(W_{\omega,\eta}\), and its scenario-dependent right-hand side in \(h_\omega\); the linear dependence on upstream decisions \(y\), \(x\), and \(I^0\) is represented by linking matrices \(T_\omega\), \(U_\omega\), and \(V_\omega\). Denoting the nonnegative dual vector by \(\lambda\), problem \eqref{eq:Zdef} and its dual feasible polyhedron \(\Lambda_{\omega,\eta}\) take the form
\begin{align}
\phi_\omega(x,y,\eta)
&= \min\bigl\{c_{3,\omega,\eta}^{\top}\xi : W_{\omega,\eta}\xi \ge h_\omega + T_\omega y + U_\omega x + V_\omega I^0,\ \xi \ge 0\bigr\},
\label{eq:abstractprimal_affine}\\*
\Lambda_{\omega,\eta}
&= \bigl\{\lambda\ge 0 : W_{\omega,\eta}^{\top}\lambda \le c_{3,\omega,\eta}\bigr\}.
\label{eq:dualfset}
\end{align}
Because \(m_e(\omega,\eta)\) multiplies \(u_e\) in \eqref{eq:reqarc} while post-restoration travel-time multipliers scale transport costs in \(c_{3,\omega,\eta}\), both \(W_{\omega,\eta}\) and \(c_{3,\omega,\eta}\) depend on \((\omega,\eta)\). Consistent with Remark~\ref{rem:pair_specific_lp}, \(\Lambda_{\omega,\eta}\) is specific to \((\omega,\eta)\), so dual multipliers and optimality cuts are constructed pair by pair.

\begin{proposition}
\label{prop:affinerecourse}
For any fixed \((x,I^0,R^0)\in X\), \(y\in Y(x,\omega)\), and \(\eta\in\mathcal V_\omega\), the Layer~3 value function admits the dual representation
\begin{equation}
\phi_\omega(x,y,\eta)
= \max_{\lambda\in\Lambda_{\omega,\eta}} \lambda^\top\bigl(h_\omega + T_\omega y + U_\omega x + V_\omega I^0\bigr).
\label{eq:abstractdual_affine}
\end{equation}
\end{proposition}
\begin{proof}
For fixed \((\omega,\eta)\), the coefficients \(m_e(\omega,\eta)\) are constant and \eqref{eq:abstractprimal_affine} is a linear program in \(\xi\ge 0\). By Proposition~\ref{prop:rcr}, the primal problem is feasible with a finite optimum, so linear programming strong duality yields \eqref{eq:abstractdual_affine}.
\end{proof}

Every dual feasible multiplier \(\lambda\in\Lambda_{\omega,\eta}\) induces the pair-specific affine optimality cut
\begin{equation}
\varphi_\omega \ge \lambda^\top h_\omega + \lambda^\top T_\omega y^\omega + \lambda^\top U_\omega x + \lambda^\top V_\omega I^0.
\label{eq:innerbenderscut}
\end{equation}

\begin{proposition}
\label{prop:innercuts}
For any \(\lambda\in\Lambda_{\omega,\eta}\) (\(\eta\in\mathcal V_\omega\)), inequality \eqref{eq:innerbenderscut} underestimates \(\phi_\omega(x,y^\omega,\eta)\) for every feasible \((x,I^0,R^0,y^\omega)\) and is tight at the current incumbent whenever \(\lambda\) is dual optimal there. Moreover, the finite family of cuts \eqref{eq:innerbenderscut} over the extreme points of \(\Lambda_{\omega,\eta}\) is equivalent to the copied primal recourse epigraph \(\varphi_\omega\ge\phi_\omega(x,y^\omega,\eta)\).
\end{proposition}
\begin{proof}
Weak duality implies \(\lambda^\top(h_\omega+T_\omega y^\omega+U_\omega x+V_\omega I^0)\le c_{3,\omega,\eta}^\top\xi\) for every feasible \(\xi\ge 0\), which yields \eqref{eq:innerbenderscut}, and strong duality establishes equality at a dual-optimal \(\lambda\). Because \(\Lambda_{\omega,\eta}\) is a nonempty polyhedron whose maximum in \eqref{eq:abstractdual_affine} is finite and attained at one of its finitely many extreme points, the full extreme-point cut family is equivalent to \(\varphi_\omega\ge\phi_\omega(x,y^\omega,\eta)\), whereas any finite subset provides a valid lower approximation.
\end{proof}

\subsection{Restricted master problems, cut channels, and scenario separation}
\label{subsec:outer_master_bounds}

For a fixed \(\omega\in\Omega\), let \(\mathcal S_\omega^{\mathrm{in}}=\{\eta^1,\dots,\eta^N\}\subseteq\mathcal V_\omega\) denote its active restoration scenario set. The restricted inner master problem is
\begin{subequations}
\label{eq:fixedomegaRM}
\begin{align}
Q_\omega^{N}(x) =
\min_{y,\varphi,\{\xi^n\}_{n=1}^N}\quad
& C_{2\omega}(y)+\varphi,
\label{eq:fixedomegaRMobj}\\*
\text{s.t.}\quad
& y\in Y(x,\omega),
\label{eq:fixedomegaRMy}\\*
& \xi^n\in \Xi(x,\omega,\eta^n,y),
&& \forall n\in\{1,\dots,N\},
\label{eq:fixedomegaRMz}\\*
& \varphi \ge C_{3\omega\eta^n}(\xi^n),
&& \forall n\in\{1,\dots,N\}.
\label{eq:fixedomegaRMphi}
\end{align}
\end{subequations}
Problem \eqref{eq:fixedomegaRM} represents all scenarios in \(\mathcal S_\omega^{\mathrm{in}}\) exactly---via copied primal recourse blocks \eqref{eq:fixedomegaRMz}--\eqref{eq:fixedomegaRMphi} or equivalently via cuts \eqref{eq:innerbenderscut}---and lower-bounds \(Q_\omega(x)\) whenever \(\mathcal S_\omega^{\mathrm{in}}\subset\mathcal V_\omega\), extending integer \(L\)-shaped and C\&CG masters to a shared Layer~2 vector \(y\) \citep{LaporteLouveaux1993,ZengZhao2013,SanciDaskin2021}. Given incumbent \(x^k\) and Layer~2 pair \((y^{k,\omega},\varphi_\omega^k)\), the inner separation oracle and violation are
\begin{align}
\mathcal O_{\mathrm{in}}(\bar y,\omega)
&:= \max_{\eta\in\mathcal V_\omega}\min_{\xi\in\Xi(x,\omega,\eta,\bar y)} C_{3\omega\eta}(\xi)
= \max_{\eta\in\mathcal V_\omega}\phi_\omega(x,\bar y,\eta),
\label{eq:inneroracle}\\*
\Delta_\omega^{\mathrm{in},k}
&:= \max_{\eta\in\mathcal V_\omega}\bigl\{\phi_\omega(x^k,y^{k,\omega},\eta)-\varphi_\omega^k\bigr\}.
\label{eq:innerviol}
\end{align}
By Proposition~\ref{prop:rso_extreme}, both \eqref{eq:inneroracle} and \eqref{eq:innerviol} are evaluated exactly by scanning the finite set \(\mathcal V_\omega\), without requiring a common dual polyhedron across \(\eta\).

At the outer level, let \(\mathcal S^{\mathrm{out}}\subseteq\Omega\) denote the active disruption scenario set. For each \(\omega=(\ell,r)\in\mathcal S^{\mathrm{out}}\), let \(\mathcal C_\omega\) be its set of generated affine optimality cuts \eqref{eq:innerbenderscut} with coefficients \((\alpha_c,\beta_c,\gamma_c,\zeta_c) = (\lambda^\top h_\omega,\lambda^\top T_\omega,\lambda^\top U_\omega,\lambda^\top V_\omega)\) (equivalently represented by copied primal recourse blocks over \(\mathcal S_\omega^{\mathrm{in}}\)). The restricted outer master problem is
\begin{subequations}
\label{eq:outermaster}
\begin{align}
\underline Z(\mathcal S^{\mathrm{out}})
= \min\quad
& C_1(x,I^0,R^0)
+ \chi
+ \sum_{\ell\in\mathcal L}\pi^{\mathrm{up}}_\ell\mu_\ell^+
- \sum_{\ell\in\mathcal L}\pi^{\mathrm{lo}}_\ell\mu_\ell^-,
\label{eq:outermasterobj}\\*
\text{s.t.}\quad
& (x,I^0,R^0)\in X,
\label{eq:outermasterstage1}\\*
& \chi+\mu_\ell^+-\mu_\ell^-\ge \theta_\ell,
&& \forall \ell\in\mathcal L,
\label{eq:outerprobdual}\\*
& y^{\omega}\in Y(x,\omega),
&& \forall \omega=(\ell,r)\in\mathcal S^{\mathrm{out}},
\label{eq:outermastery}\\*
& \varphi_\omega \ge \alpha_c+\beta_c^\top y^\omega+\gamma_c^\top x+\zeta_c^\top I^0,
&& \forall c\in\mathcal C_\omega,\ \omega\in\mathcal S^{\mathrm{out}},
\label{eq:outermastercuts}\\*
& \theta_\ell \ge C_{2\omega}(y^{\omega})+\varphi_{\omega},
&& \forall \omega=(\ell,r)\in\mathcal S^{\mathrm{out}},
\label{eq:outermastertheta}\\*
& \mu_\ell^+,\mu_\ell^-\ge 0,
&& \forall \ell\in\mathcal L.
\label{eq:outerprobdualnonneg}
\end{align}
\end{subequations}
The restricted outer master \eqref{eq:outermaster} relaxes \eqref{eq:rso_DE} in both outer disruption scenarios and inner cuts, reducing to a weighted sum over fixed probabilities when \(\Pi=\Pi^0\). To expose how the optimality cuts \eqref{eq:outermastercuts} transmit post-restoration shadow prices back to upstream preparedness and staging, define Layer~2 outbound relief released from depot \(i\) as \(O_{ip}^{0,\omega}:=\sum_{e\in\delta^+(i)}f_{ep}^{0,\omega}+\sum_{j\in J}q_{ijp}^{0,\omega}\), so that \(I_{ip}^0 - O_{ip}^{0,\omega}\ge 0\) measures residual depot stock carried into Layer~3 under \eqref{eq:depotcum}. Letting \(\lambda^{\mathrm{node}}\), \(\lambda^{\mathrm{dem}}\), \(\lambda^{\mathrm{inv}}\), and \(\lambda^{\mathrm{air}}\) denote the nonnegative dual multiplier blocks associated with node-level material balance \eqref{eq:nodecons}, cumulative demand satisfaction \eqref{eq:shortage}, cumulative depot release \eqref{eq:depotcum}, and Layer~3 aerial bypass \eqref{eq:dr1}, the decision-dependent terms in \eqref{eq:innerbenderscut} and \eqref{eq:outermastercuts} decompose into four operational channels:
\begin{equation}
\beta_c^\top y^\omega + \gamma_c^\top x + \zeta_c^\top I^0
=
-\bigl(\lambda^{\mathrm{node}}\bigr)^\top b^\omega
-\bigl(\lambda^{\mathrm{dem}}\bigr)^\top D^{0,\omega}
-\bigl(\lambda^{\mathrm{inv}}\bigr)^\top \bigl(I^0 - O^{0,\omega}\bigr)
+\gamma_{\omega,\eta}(\lambda)^\top x.
\label{eq:cut_channels}
\end{equation}
Each term in \eqref{eq:cut_channels} carries a direct logistics interpretation: staged repair stock \(b^\omega\) reduces post-restoration repair scarcity; pre-restoration net delivery \(D^{0,\omega}\) lowers residual demand shortages; residual depot stock \(I^0 - O^{0,\omega}\) prices cross-stage inventory availability---simultaneously rewarding upfront relief stocking \(I^0\) and discouraging excessive Layer~2 withdrawals \(O^{0,\omega}\) when depots tighten; and depot activation \(x\) unlocks Layer~3 aerial bypass (where \(\gamma_{\omega,\eta}(\lambda)\le 0\) from negated upper bounds \eqref{eq:dr1}). Full block matrices and the eight-block dual table appear in \ref{app:alg_proofs}.

\begin{proposition}
\label{prop:validLB}
For any active outer set \(\mathcal S^{\mathrm{out}}\subseteq\Omega\) and valid cut collections \(\{\mathcal C_\omega\}_{\omega\in\mathcal S^{\mathrm{out}}}\), the optimal value \(\underline Z(\mathcal S^{\mathrm{out}})\)---and any solver-reported valid mixed-integer lower bound for \eqref{eq:outermaster}---is a valid lower bound on Problem~\(P_{\mathrm{RSO}}\) \eqref{eq:rso_main}. Complete inner separation over \(\mathcal V_\omega\) for all \(\omega\in\mathcal S^{\mathrm{out}}\) is additionally required so that recourse at the candidate solution is evaluated exactly before termination.
\end{proposition}
\begin{proof}
By Proposition~\ref{prop:innercuts}, every cut in \(\mathcal C_\omega\) is valid, so \eqref{eq:outermastercuts} never overestimates \(\Psi_\omega(x,y^\omega)\) for any \(\omega\in\mathcal S^{\mathrm{out}}\). Restricting the level-wise maximum in \eqref{eq:rso_DE} to \(\mathcal S^{\mathrm{out}}\cap\Omega_\ell\) cannot increase the optimal objective, making \(\underline Z(\mathcal S^{\mathrm{out}})\) and any valid solver lower bound valid for \eqref{eq:rso_main}. Complete inner separation verifies that recourse at the candidate incumbent is not underestimated prior to termination.
\end{proof}

To obtain a valid upper bound and detect any omitted disruption scenario violating the master approximation, we evaluate exact recourse \(Q_\omega(x^k)\) across \(\Omega\) at the candidate first-layer design. Aggregating level-wise worst costs over \(\Pi\) gives upper bound \(\mathrm{UB}^k\) (best bound \(\overline Z^k=\min_{t\le k}\mathrm{UB}^t\)), while comparing inactive scenarios against master epigraphs gives outer violation \(\Delta^{\mathrm{out},k}\) and worst scenario \(\omega^\star\):
\begin{align}
\mathrm{UB}^k
&= C_1\bigl(x^k,(I^0)^k,(R^0)^k\bigr)
+ \max_{\boldsymbol{\pi}\in\Pi}\sum_{\ell\in\mathcal L}\pi_\ell\Theta_\ell(x^k),
\label{eq:ubdef}\\*
\Delta^{\mathrm{out},k}
&:= \max_{\omega=(\ell,r)\in\Omega\setminus\mathcal S^{\mathrm{out}}}\bigl\{Q_\omega(x^k)-\theta_\ell^k\bigr\},
\label{eq:outerviol}\\*
\omega^\star
&\in \argmax_{\omega=(\ell,r)\in\Omega\setminus\mathcal S^{\mathrm{out}}}\bigl\{Q_\omega(x^k)-\theta_\ell^k\bigr\}.
\label{eq:worstout}
\end{align}
Evaluating \eqref{eq:ubdef} via \eqref{eq:probdual} and scanning \(\Omega\setminus\mathcal S^{\mathrm{out}}\) in \eqref{eq:outerviol}--\eqref{eq:worstout} avoids global bilinear optimization; when \(\Delta^{\mathrm{out},k}>0\), \(\omega^\star\) and its cuts enter \(\mathcal S^{\mathrm{out}}\).

\subsection{Integrated nested decomposition algorithm and convergence}
\label{subsec:alg_summary}

Algorithm~\ref{alg:outer} formalizes the integrated NCCG procedure illustrated in Figure~\ref{fig:algo}. Starting from an active set \(\mathcal S^{\mathrm{out}}_0\subseteq\Omega\) covering every severity level \(\ell\in\mathcal L\) and nonempty inner sets \(\mathcal S_\omega^{\mathrm{in}}\subseteq\mathcal V_\omega\), each outer iteration \(k\) alternates solving the restricted outer master \eqref{eq:outermaster} and separating all active \(\omega\in\mathcal S^{\mathrm{out}}\) over \(\mathcal V_\omega\) until \(\Delta_\omega^{\mathrm{in},k}\le 0\) for all \(\omega\in\mathcal S^{\mathrm{out}}\) under MIP tolerance \(\tau_{\mathrm{mip}}\le\varepsilon_{\mathrm{gap}}\). It then records the valid lower bound
\begin{equation}
\mathrm{LB}^k \le \underline Z(\mathcal S^{\mathrm{out}}),
\label{eq:lbdef}
\end{equation}
evaluates \(Q_\omega(x^k)\) across every \(\omega\in\Omega\) by solving the restricted inner master \eqref{eq:fixedomegaRM} to \(\Delta_\omega^{\mathrm{in}}\le 0\), updates \(\overline Z^k=\min_{t\le k}\mathrm{UB}^t\), and tests the relative optimality gap
\begin{equation}
\mathrm{Gap}^k
:= \frac{\overline Z^k-\mathrm{LB}^k}{\max\{1,|\overline Z^k|\}}
\le \varepsilon_{\mathrm{gap}},
\label{eq:gaptest}
\end{equation}
adding the most violated disruption scenario \(\omega^\star\) from \eqref{eq:worstout} if \eqref{eq:gaptest} is not yet met.

\begin{algorithm}[!ht]
\setstretch{1.06}\small
\caption{Nested column-and-constraint generation (NCCG) algorithm for disaster-level RSO}
\label{alg:outer}
\begin{algorithmic}[1]
\Require Initial active disruption set \(\mathcal S^{\mathrm{out}}_0\subseteq\Omega\) with \(\mathcal S^{\mathrm{out}}_0\cap\Omega_\ell\neq\emptyset\) (\(\forall\ell\in\mathcal L\)), nonempty initial restoration sets \(\{\mathcal S_\omega^{\mathrm{in}}\}_{\omega\in\mathcal S^{\mathrm{out}}_0}\), MIP tolerance \(\tau_{\mathrm{mip}}\le\varepsilon_{\mathrm{gap}}\), and gap tolerance \(\varepsilon_{\mathrm{gap}}>0\).
\Ensure \(\varepsilon_{\mathrm{gap}}\)-optimal first-layer policy \((x^{\star},(I^0)^{\star},(R^0)^{\star})\) and upper bound \(\overline Z^k\).
\State Set \(\mathcal S^{\mathrm{out}}\leftarrow\mathcal S^{\mathrm{out}}_0\), initialize cut/block pools \(\{\mathcal C_\omega\}_{\omega\in\mathcal S^{\mathrm{out}}}\), set \(\overline Z^0\leftarrow+\infty\), and \(k\leftarrow 0\).
\Repeat
    \State Set \(k\leftarrow k+1\).
    \Repeat
        \State Solve the restricted outer master \eqref{eq:outermaster} to MIP gap tolerance \(\tau_{\mathrm{mip}}\).
        \State Compute \(\Delta_\omega^{\mathrm{in},k}\) via \eqref{eq:innerviol} across \(\mathcal V_\omega\) for every active \(\omega\in\mathcal S^{\mathrm{out}}\).
        \For{each \(\omega\in\mathcal S^{\mathrm{out}}\) with \(\Delta_\omega^{\mathrm{in},k}>0\)}
            \State Pick a maximizer \(\eta^\star\in\mathcal V_\omega\) of \eqref{eq:innerviol}; add its copied primal block \eqref{eq:fixedomegaRMz}--\eqref{eq:fixedomegaRMphi} (or extreme-point cut \eqref{eq:innerbenderscut}) to \(\mathcal C_\omega\).
        \EndFor
    \Until{\(\Delta_\omega^{\mathrm{in},k}\le 0\) for all \(\omega\in\mathcal S^{\mathrm{out}}\)}
    \State Record lower bound \(\mathrm{LB}^k\) from the final restricted-master solve via \eqref{eq:lbdef}.
    \For{each disruption scenario \(\omega\in\Omega\)}
        \State Compute \(Q_\omega(x^k)\) exactly by iterating restricted inner master \eqref{eq:fixedomegaRM} and inner separation \eqref{eq:inneroracle} over \(\mathcal V_\omega\) until \(\max_{\eta\in\mathcal V_\omega}\{\phi_\omega(x^k,\bar y,\eta)-\bar\varphi\}\le 0\).
    \EndFor
    \State Compute \(\mathrm{UB}^k\) via \eqref{eq:ubdef}, update \(\overline Z^k\leftarrow\min\{\overline Z^{k-1},\mathrm{UB}^k\}\), and find \(\Delta^{\mathrm{out},k},\omega^\star\) via \eqref{eq:outerviol}--\eqref{eq:worstout}.
    \If{\(\mathrm{Gap}^k \le \varepsilon_{\mathrm{gap}}\) in \eqref{eq:gaptest}}
        \State \Return incumbent corresponding to \(\overline Z^k\).
    \ElsIf{\(\Delta^{\mathrm{out},k}>0\)}
        \State Set \(\mathcal S^{\mathrm{out}}\leftarrow\mathcal S^{\mathrm{out}}\cup\{\omega^\star\}\) and initialize \(\mathcal C_{\omega^\star}\) with blocks or cuts from step~13.
    \EndIf
\Until{termination}
\end{algorithmic}
\end{algorithm}

\begin{proposition}
\label{prop:bounds}
When \eqref{eq:outermaster} is solved to the prescribed MIP gap tolerance after each enrichment of \(\mathcal S^{\mathrm{out}}\) or \(\{\mathcal C_\omega\}\), the sequence \((\mathrm{LB}^k)_k\) is nondecreasing and \((\overline Z^k)_k=(\min_{t\le k}\mathrm{UB}^t)_k\) is nonincreasing.
\end{proposition}
\begin{proof}
Inserting inner cuts (or copied primal recourse blocks) and disruption scenarios only restricts the feasible region of \eqref{eq:outermaster}, so \(\mathrm{LB}^k\) cannot decrease. Each \(\mathrm{UB}^t\) evaluates a feasible Layer~1 policy over \(\Omega\), so \(\overline Z^k\) cannot increase.
\end{proof}

\begin{theorem}
\label{thm:convergence}
Suppose every fixed-pair Layer~3 linear program is solved to global optimality and each final restricted-master solve returns a valid lower bound with an incumbent meeting \(\tau_{\mathrm{mip}}\le\varepsilon_{\mathrm{gap}}\). Then Algorithm~\ref{alg:outer} terminates after finitely many inner and outer iterations, and the returned Layer~1 policy is \(\varepsilon_{\mathrm{gap}}\)-optimal, within the prescribed solver tolerances, over \(\Omega\) and \(\{\mathcal V_\omega\}_{\omega\in\Omega}\).
\end{theorem}
\begin{proof}
For any fixed \(\mathcal S^{\mathrm{out}}\), inserting a copied primal recourse block \eqref{eq:fixedomegaRMz}--\eqref{eq:fixedomegaRMphi} for \((\omega,\eta^\star)\) enforces \(\varphi_\omega\ge\phi_\omega(x,y^\omega,\eta^\star)\) completely, so each \(\eta\in\mathcal V_\omega\) is activated at most once (at most \(|\mathcal V_\omega|\) activations per \(\omega\)). Equivalently, adding affine cuts \eqref{eq:innerbenderscut} at optimal extreme points of \(\Lambda_{\omega,\eta}\) can generate only finitely many distinct cuts across finite \(\mathcal V_\omega\) by Proposition~\ref{prop:innercuts}; hence the inner loop terminates finitely. Since \(\Omega\) is finite and each outer enrichment adds an inactive \(\omega^\star\in\Omega\setminus\mathcal S^{\mathrm{out}}\) at most once, the outer loop takes at most \(|\Omega|\) iterations. Proposition~\ref{prop:validLB} yields \(\mathrm{LB}^k\le Z^\star\) and complete evaluation over \(\Omega\) yields \(Z^\star\le\overline Z^k\), so \eqref{eq:gaptest} guarantees \(\varepsilon_{\mathrm{gap}}\)-optimality; complete proofs appear in \ref{app:alg_proofs}.
\end{proof}

\subsection{Valid inequalities, preprocessing, and acceleration strategies}
\label{subsec:alg_enhancements}

We incorporate three exact enhancements that tighten the restricted master and reduce LP separation effort without altering the optimal value of \eqref{eq:rso_main}. First, offline dominance screening (Proposition~\ref{prop:dominated_event}) removes dominated scenarios within each \(\Omega_\ell\) while preserving every \(\Theta_\ell(x)\), and severity-ranked initialization seeds \(\mathcal S^{\mathrm{out}}_0\) with nominal-like, demand-heavy, access-heavy, and jointly severe scenarios across all levels.

Second, we strengthen active scenario blocks with two families of valid inequalities (Propositions~\ref{prop:cover}--\ref{prop:inventoryreserve} of \ref{app:reformulation_proofs}). Whenever damaged arcs share staging nodes, summing \eqref{eq:reqarc} over any subset \(B\subseteq E_R\) and applying node-level balance \eqref{eq:nodecons} over \(R(B)=\bigcup_{e\in B} R(e)\) yields the restoration cover inequality
\begin{equation}
\sum_{e\in B} m_e(\omega,\eta) u_e
\le
\sum_{v\in R(B)} b_v
+
\sum_{e\in B} g_e,
\qquad
\forall B\subseteq E_R,\ \omega\in\Omega,\ \eta\in\mathcal V_\omega,
\label{eq:coverineq}
\end{equation}
which exposes repair-material competition among corridors sharing staging points. Using each arc's smallest repair requirement across \(\mathcal V_\omega\) yields a weaker screening cover valid before inner separation, applied selectively to shared-staging, bottleneck-corridor, and positive-restoration subsets. Whenever optional critical floors \eqref{eq:firstwavefloor} are active for critical nodes \(\mathcal C_p\), systemwide pre-restoration inventory conservation imposes the reserve lower bound
\begin{equation}
\sum_{i\in I} I_{ip}^{0}
\ge
\max_{\omega\in\Omega}
\sum_{j\in\mathcal C_p} \underline\beta_{jp} d_{jp}(\omega),
\qquad
\forall p\in\mathcal K,
\label{eq:inventoryreserve}
\end{equation}
eliminating understocked first-layer incumbents early in the master search.

Third, dual multipliers from similar scenario pairs warm-start LP solves while reconstructing every cut strictly from target-pair data \((\omega',\eta')\) (\ref{app:alg_proofs}). Early outer iterations may also use an adaptive separation tolerance or screen higher-severity levels first to reduce transient LP effort; before termination, zero tolerance and full evaluation over \(\Omega\) and \(\mathcal V_\omega\) ensure convergence to the identical optimum (evaluated in Section~\ref{subsec:alg_effectiveness}).

\section{Computational Experiments}
\label{sec:experiments}

This section evaluates the proposed model and nested decomposition algorithm along three dimensions mirroring the contributions in Section~\ref{sec:intro}. First, we examine algorithmic exactness, runtime decomposition, and restricted-master sparsity over the finite discrete scenario sets. Second, we evaluate out-of-sample resilience as post-disaster operating conditions deteriorate, comparing Proposed RSO against deterministic, stochastic, and pooled robust reference policies across stress levels, paired statistical tests, and multiple network topologies. Third, we conduct structural diagnostics on restoration chronology and node-level material balance, followed by operational sensitivity analyses and managerial insights.

The guiding interpretation is deliberately balanced. Proposed RSO is not intended to attain the lowest value of every individual cost component. Rather, as post-disaster conditions deteriorate, it trades a contained preparedness premium for lower tail-recourse exposure, reduced reliance on costly external emergency repair, and stronger protection of critical demand. Pooled robust optimization (Pooled RO) serves as a high-conservatism, high-cost boundary reference rather than a policy that Proposed RSO dominates across all metrics.

Every policy is optimized over the finite disruption scenario set \(\Omega\) and conditional restoration scenario sets \(\{\mathcal V_\omega\}_{\omega\in\Omega}\) from Section~\ref{subsec:rso_uncertainty}, whereas policy performance is evaluated on independently generated held-out realizations that never modify \(\Omega\) or \(\{\mathcal V_\omega\}_{\omega\in\Omega}\). All policies share identical instance files, discrete scenario sets, hardware, and Gurobi~12.0 solver settings: final restricted-master solves use a relative MIP gap tolerance of \(10^{-6}\), fixed-scenario linear programs use feasibility and optimality tolerances of \(10^{-8}\), and each solve runs under an \(1{,}800\)-second wall-clock limit. Public technical manuals, full case-wise scenario-set evaluation counts, and intermediate stress-ladder metrics appear in \ref{app:supplements}.

\subsection{Test cases, parameter calibration, and evaluation setting}
\label{subsec:exp_design}

We construct five synthetic disrupted-network test cases representing post-disaster access loss, gateway damage, scarce repair stock, and spatially concentrated critical demand. Demand nodes derive from service-region clusters scaled by exposure weights, candidate depots sit at logistics access points serving major corridors, and simplified road skeletons preserve connectors, gateways, bridges, bottleneck links, and high-betweenness arterials. Disaster severity is partitioned into four planning levels (\(\mathcal L=\{\mathrm{Light},\mathrm{Moderate},\mathrm{Severe},\mathrm{Extreme}\}\)) shared across all cases.

Within each severity level \(\ell\in\mathcal L\), demand nodes and road arcs are grouped into coarse spatial and betweenness clusters so that local demand surges coincide with degraded local corridors. Candidate disruption scenarios \(\Omega^0\) are enumerated from admissible cluster-severity combinations under coarse spatial budget rules, after which duplicates and dominated scenarios within each level are eliminated offline via Proposition~\ref{prop:dominated_event} without altering any level-wise worst-case value \(\Theta_\ell(x)\). Conditional on each surviving disruption scenario \(\omega\in\Omega\), the finite conditional restoration scenario set \(\mathcal V_\omega\) is constructed from the budgeted uncertainty template \eqref{eq:UMomega}--\eqref{eq:c1_omegaeta} in Section~\ref{subsec:rso_uncertainty}, consistent with Proposition~\ref{prop:rso_extreme}. Table~\ref{tab:instance_design} summarizes the five network cases and their discrete scenario-set dimensions, where the numeral in each identifier denotes the node count.

\begin{table}[!ht]
\centering
\footnotesize
\begin{threeparttable}
\caption{Disrupted-network test cases and discrete scenario-set dimensions.}
\label{tab:instance_design}
\setlength{\tabcolsep}{5pt}
\renewcommand{\arraystretch}{1.11}
\begin{tabular}{lccccccc}
\toprule
Case & Arcs & Depots
& \makecell{Demand\\nodes}
& \makecell{Critical\\nodes}
& \makecell{Restorable\\arcs}
& \(|\Omega|\)
& \(|\mathcal V_\omega|\) \\
\midrule
A12 & 30  & 3 & 4  & 2 & 4  & 8  & 5 \\
A24 & 66  & 3 & 8  & 3 & 6  & 12 & 6 \\
B24 & 66  & 3 & 8  & 3 & 7  & 12 & 6 \\
B36 & 102 & 4 & 11 & 5 & 10 & 16 & 8 \\
C30 & 86  & 4 & 9  & 4 & 8  & 16 & 6 \\
\bottomrule
\end{tabular}
\begin{tablenotes}[flushleft]
\scriptsize
\item \textit{Notes.} The numeral in each case identifier gives the total node count \(|V|\); total discrete scenario pairs equal \(|\Omega|\times|\mathcal V_\omega|\) (ranging from \(40\) on A12 to \(128\) on B36).
\end{tablenotes}
\end{threeparttable}
\end{table}

Structural parameter ranges are guided by transportation-lifeline fragility manuals and emergency-logistics studies \citep{FEMA_Hazus2024,LiuEtAl2023_TRE} (with full public technical reports cataloged in Table~\ref{tab:app_data_links} of \ref{app:supplements}); these sources anchor engineering calibration scales rather than fitting a local historical hazard-frequency model. Table~\ref{tab:calib_params} consolidates the baseline calibration attributes shared across all cases. Nominal severity probabilities \(\boldsymbol{\pi}^0=(0.47,0.31,0.16,0.06)\) and baseline interval half-width \(0.08\) define the ambiguity set \(\Pi\) in \eqref{eq:prob_interval}. Conditional on each disruption scenario \(\omega=(\ell,r)\), demand surges rise with severity while surviving road availability declines with link exposure and severity, concentrating baseline capacity loss on gateway bottlenecks (\(0.88\)) relative to backbone links (\(0.22\)). Post-revelation travel-time multipliers and residual repair requirements scale with road class, exposure, and vulnerability, and full restoration recovers up to \(95\%\) of lost link capacity. Direct aerial bypass is calibrated at a \(0.20\) capacity ratio relative to corridor demand scale at a \(4.0\times\) unit transport cost multiplier (varied to \(50\%\) and \(150\%\) in Section~\ref{subsec:param_sensitivity}). External emergency repair is capped at \(\bar g_e=\chi_e m_e^{\max}\) with baseline calibration \(\chi_e=0.40\) and a \(5.0\times\) unit penalty multiplier (yielding the baseline Proposed RSO plans in Tables~\ref{tab:oos} and~\ref{tab:param_sensitivity}), while Section~\ref{subsec:param_sensitivity} evaluates tightened contingency caps \(\chi_e\in\{0,0.05,0.10,0.20\}\). Unmet demand carries a base penalty of \(28.0\) scaled by \(2.5\times\) at priority critical nodes.

\begin{table}[!ht]
\centering
\footnotesize
\caption{Baseline parameter calibration attributes and stress-ladder scaling.}
\label{tab:calib_params}
\setlength{\tabcolsep}{4pt}
\renewcommand{\arraystretch}{1.11}
\begin{tabularx}{\textwidth}{@{}>{\raggedright\arraybackslash}p{5.45cm}>{\raggedright\arraybackslash}p{3.45cm}X@{}}
\toprule
Parameter attribute & Baseline value & Role in calibration and evaluation \\
\midrule
Severity-level probabilities \(\boldsymbol{\pi}^0\) & \((0.47,0.31,0.16,0.06)\) & Light, Moderate, Severe, Extreme planning classes \\
Probability ambiguity half-width & \(0.08\) & Interval bounds \(\pi_\ell^{\mathrm{lo}},\pi_\ell^{\mathrm{up}}\) in \eqref{eq:prob_interval} \\
Demand inflation / extreme factor & \(1.42\;/\;1.10\) & Cross-level demand spread and extreme uplift \\
Gateway vs.\ backbone availability loss & \(0.88\;/\;0.22\) & Baseline capacity loss by link criticality \\
Full-restoration recovery factor & \(0.95\) & Recoverable share \(\Delta_e\) of lost arc capacity \\
Aerial-bypass capacity / cost & \(0.20\;/\;4.0\) & Varied to \(50\%\) and \(150\%\) in Section~\ref{subsec:param_sensitivity} \\
Repair prep., transport, effort & \(1.5\;/\;0.3\;/\;1.0\) & Unit costs for \(R_i^0\), \(r_e\), and \(u_e\) \\
External emergency repair cap ratio \(\chi_e\) & \(0.40\) & Tightened over \(\{0,0.05,0.10,0.20\}\) in Section~\ref{subsec:param_sensitivity} \\
External repair penalty multiplier & \(5.0\) & Contingency penalty relative to routine repair \\
Shortage penalty / critical multiplier & \(28.0\;/\;2.5\) & Unmet-demand cost \(\varrho_{jp}\) and critical priority \\
Multiplicative stress-ladder rungs & \(1.00,1.05,1.10,1.20,1.30\) & Joint Baseline--Extreme scaling of four stressors \\
\bottomrule
\end{tabularx}
\end{table}

The five cases serve complementary analytical roles. The compact topology A12 admits a directly solvable deterministic equivalent for verifying exact objective agreement across replications, while A24 and the larger \(102\)-arc network B36 examine decomposition runtime scaling and restricted-master sparsity. Case B24 serves as the primary test case for worsening-ladder policy comparison, paired statistical analysis, structural diagnostics, and operational sensitivity, whereas B24, B36, and the distinct \(86\)-arc regional topology C30 jointly evaluate cross-case robustness. Across these cases, five planning policies are compared:
\begin{enumerate}\setlength{\itemsep}{1pt}\setlength{\parskip}{0pt}\setlength{\parsep}{0pt}
\item \textit{Deterministic-nominal policy (DN)}: plans first-layer preparedness \((x,I^0,R^0)\) on nominal demand, surviving road availability, travel times, and repair requirements without uncertainty hedging.
\item \textit{Mean-severity policy (MS)}: plans on a single representative expected-severity disruption and restoration state averaged across planning levels.
\item \textit{Stochastic program (SP)}: minimizes expected recourse over \(\Omega\) using nominal within-scenario restoration parameters, corresponding to the singleton-ambiguity, nominal-recourse reduction in Remark~\ref{rem:rso_ro}.
\item \textit{Proposed RSO}: optimizes Problem~\(P_{\mathrm{RSO}}\) in \eqref{eq:rso_main}, combining the severity-probability ambiguity set \(\Pi\) with within-level disruption scenarios \(\Omega_\ell\) and conditional restoration scenarios \(\mathcal V_\omega\).
\item \textit{Pooled RO}: collapses all disruption scenarios in \(\Omega\) under a single global worst-case operator (matching the second reduction in Remark~\ref{rem:rso_ro}), establishing an upper-conservatism reference.
\end{enumerate}

For out-of-sample evaluation, an independent simulation generator draws realizations without altering \(\Omega\) or \(\{\mathcal V_\omega\}_{\omega\in\Omega}\): it first samples a severity level from the evaluation distribution, then generates correlated cluster-level demand-surge, road-availability-loss, and pre-restoration travel-time deviations, and finally draws conditional post-revelation travel-time and residual repair-requirement deviations given the realized disruption state. To examine performance under intensifying post-disaster stress, a single multiplicative ladder jointly scales all four stressors across five settings: Baseline (\(1.00\)), Mild (\(1.05\)), Medium (\(1.10\)), Severe (\(1.20\)), and Extreme (\(1.30\)). Committed first-stage designs \((x,I^0,R^0)\) remain strictly fixed across the entire ladder without re-optimization, isolating how upfront preparedness absorbs deteriorating conditions. Within every evaluation block, all five policies face identical held-out realizations so differences reflect planning structure rather than Monte Carlo noise; sample sizes match each block and appear in every table caption (\(1{,}000\) realizations per setting on the B24 worsening ladder and structural diagnostics, \(500\) realizations per case in cross-case comparisons, \(500\) realizations at the Medium setting in operational sensitivity, and \(20\) independently resampled B24 instances for replication-level preparedness premiums). Performance is assessed via first-stage design cost, mean recourse cost, \(90\%\) tail recourse cost (average realized recourse over the worst \(10\%\) of held-out realizations), severe-level \(90\%\) recourse cost (tail recourse restricted to severe-class realizations), aggregate demand fill rate, severe-level critical-node shortage cost, post-restoration ground service share, and external emergency repair reliance (share of total repair effort supplied externally).

\subsection{Objective agreement, runtime decomposition, and scenario-set evaluation}
\label{subsec:alg_effectiveness}

\begin{figure}[!ht]
\centering
\includegraphics[width=\textwidth]{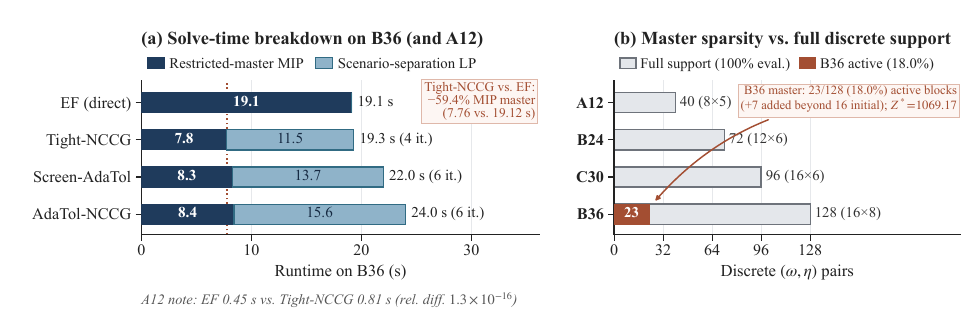}
\caption{Algorithmic runtime decomposition and restricted-master sparsity: (a)~cumulative master MIP and separation LP solve times on B36 (with A12 reference note); and (b)~full discrete scenario-pair support across solved cases alongside active master blocks on B36.}
\label{fig:alg_runtime}
\end{figure}

Table~\ref{tab:ef_agreement} and Figure~\ref{fig:alg_runtime} evaluate objective exactness, solve-time decomposition, and restricted-master sparsity across the direct deterministic equivalent (EF) and the nested decomposition variants of Section~\ref{subsec:alg_enhancements} on cases A12 and B36. On the compact case A12 (\(8\) disruption scenarios, \(40\) pairs), Tight-NCCG reproduces the EF optimal objective (\(423.87\)) with a relative discrepancy of \(1.3\times 10^{-16}\) across eight replications while scanning all \(8\) disruption scenarios and all \(40\) restoration pairs prior to termination. At this compact scale, direct solution requires \(0.45\)\,s versus \(0.81\)\,s for Tight-NCCG (\(0.34\)\,s master time plus \(0.47\)\,s separation time across \(2\) outer iterations), reflecting minor iterative separation overhead when the monolithic deterministic equivalent is small enough to solve in a single pass.

\begin{table}[!t]
\centering
\footnotesize
\begin{threeparttable}
\caption{Objective agreement, solve-time breakdown, and master sparsity on cases A12 and B36.}
\label{tab:ef_agreement}
\setlength{\tabcolsep}{3.5pt}
\renewcommand{\arraystretch}{1.11}
\begin{tabular*}{\textwidth}{@{\extracolsep{\fill}}llcccccccc@{}}
\toprule
Case & Method & Objective
& \makecell{Rel.\ diff.\\vs.\ EF}
& \makecell{Total\\(s)}
& \makecell{Master\\(s)}
& \makecell{Sep.\\(s)}
& \makecell{Outer\\iters.}
& \makecell{Active\\blocks}
& \makecell{Final\\gap} \\
\midrule
A12 & EF                 & 423.87  & reference              & 0.45  & 0.45  & 0.00  & 1 & 40/40   & -- \\
A12 & Tight-NCCG         & 423.87  & \(1.3\times 10^{-16}\) & 0.81  & 0.34  & 0.47  & 2 & --      & \(<10^{-6}\) \\
\midrule
B36 & EF                 & 1069.17 & reference              & 19.12 & 19.12 & 0.00  & 1 & 128/128 & -- \\
B36 & Tight-NCCG         & 1069.17 & \(<10^{-6}\)           & 19.29 & 7.76  & 11.54 & 4 & 23/128  & \(<10^{-6}\) \\
B36 & AdaTol-NCCG        & 1069.17 & \(<10^{-6}\)           & 23.99 & 8.41  & 15.58 & 6 & 23/128  & \(<10^{-6}\) \\
B36 & Screen-AdaTol-NCCG & 1069.17 & \(<10^{-6}\)           & 21.98 & 8.28  & 13.70 & 6 & 23/128  & \(<10^{-6}\) \\
\bottomrule
\end{tabular*}
\begin{tablenotes}[flushleft]
\scriptsize
\item \textit{Notes.} EF solves \eqref{eq:rso_DE} directly in one MIP pass. All B36 NCCG variants converge to the identical optimum \(Z^\star=1069.17\) within the \(10^{-6}\) MIP tolerance after complete evaluation over all \(16\) disruption scenarios and \(128\) restoration pairs, activating \(23/128\) blocks (\(16\) initial plus \(7\) added).
\end{tablenotes}
\end{threeparttable}
\end{table}

Moving to the larger \(102\)-arc network B36 (\(16\) disruption scenarios, \(128\) restoration pairs) exposes the structural scaling advantage of nested decomposition. Tripling the scenario-pair count from \(40\) on A12 to \(128\) on B36 increases direct EF MIP runtime more than fortyfold, from \(0.45\)\,s to \(19.12\)\,s, because the monolithic formulation carries all \(128\) coupled Layer~3 blocks simultaneously inside a single branch-and-bound tree. By contrast, all three NCCG variants---Tight-NCCG, AdaTol-NCCG, and Screen-AdaTol-NCCG---converge to the identical global optimum \(Z^\star=1069.17\) within the \(10^{-6}\) MIP tolerance while activating only \(23\) of \(128\) restoration recourse blocks (\(18.0\%\), adding only \(7\) blocks beyond the \(16\) initial blocks). As Figure~\ref{fig:alg_runtime}(a) shows, this sparse restricted-master representation reduces cumulative mixed-integer master time by \(59.4\%\) relative to EF (\(7.76\)\,s under Tight-NCCG versus \(19.12\)\,s under EF), shifting the remaining effort into independent fixed-scenario linear programs that decompose cleanly across scenarios and can be solved in parallel on larger planning instances.

Comparing the three decomposition variants on B36 further clarifies how tolerance schedules and screening interact with master-separation effort. Tight-NCCG achieves the fastest total wall-clock time (\(19.29\)\,s across \(4\) outer iterations) because tight early cuts identify the \(7\) added blocks in fewer rounds. Relaxing early separation tolerances in AdaTol-NCCG increases outer iterations to \(6\) and raises total time to \(23.99\)\,s (separation time \(15.58\)\,s) as looser early cuts require extra refinement passes before zero-tolerance termination. Adding high-severity screening in Screen-AdaTol-NCCG keeps the identical optimum and active block count (\(23/128\)) while trimming separation LP time by \(12.1\%\) (\(15.58\)\,s to \(13.70\)\,s) and total time to \(21.98\)\,s. Complete scenario-set evaluation counts across all four solved cases---full NCCG solves on A12 (\(8\) replications) and B36 (\(10\) replications) and fixed-design evaluations on B24 (\(12\) scenarios, \(72\) pairs) and C30 (\(16\) scenarios, \(96\) pairs)---appear in Table~\ref{tab:app_eval_coverage} of \ref{app:supplements}, confirming that preprocessing affects only the search path while final objectives evaluate all \(\omega\in\Omega\) and \(\eta\in\mathcal V_\omega\).

\subsection{Out-of-sample resilience, paired comparisons, and cross-case robustness}
\label{subsec:structural_policy}

\begin{figure}[!t]
\centering
\includegraphics[width=\textwidth]{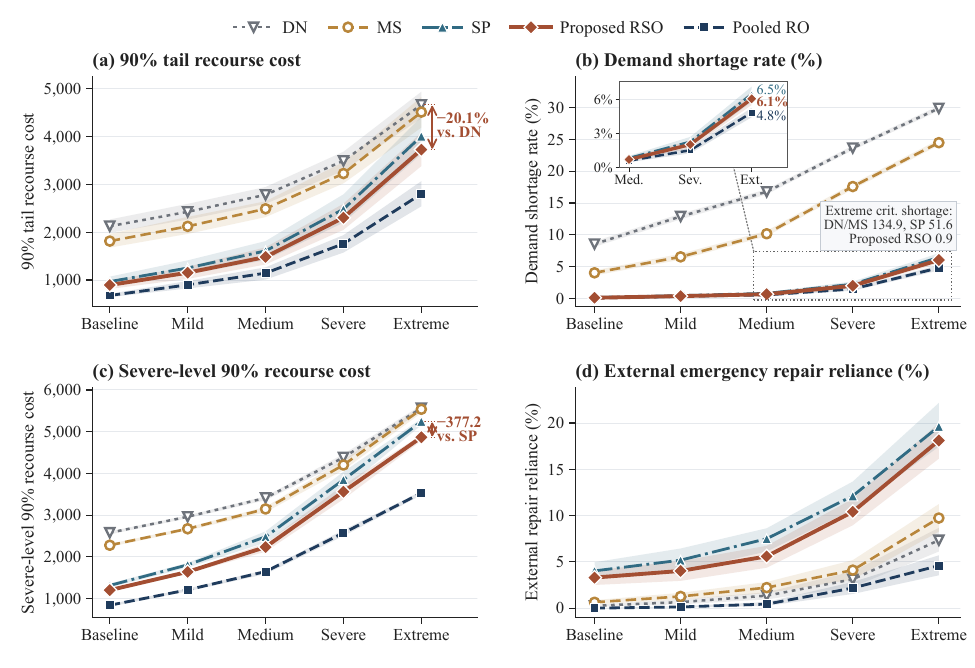}
\caption{Robustness under deteriorating conditions on B24 across the worsening ladder (shaded bands indicate \(95\%\) confidence intervals): (a)~\(90\%\) tail recourse cost; (b)~demand shortage rate with zoomed inset on prepared policies and extreme critical-shortage callout; (c)~severe-level \(90\%\) recourse cost; and (d)~external emergency repair reliance.}
\label{fig:robustness}
\end{figure}

Table~\ref{tab:oos} reports Baseline, Severe, and Extreme out-of-sample outcomes on the primary test case B24 across \(1{,}000\) held-out realizations per stress setting, while Figure~\ref{fig:robustness} traces all four performance dimensions continuously across the five-rung worsening ladder (complete Mild and Medium metrics alongside full-ladder shortage penalty costs and external repair shares appear in Table~\ref{tab:app_worsening_ext} of \ref{app:supplements}).

\begin{table}[!ht]
\centering
\footnotesize
\begin{threeparttable}
\caption{Policy performance under baseline and stressed conditions on B24 (evaluated on \(1{,}000\) held-out realizations per setting).}
\label{tab:oos}
\setlength{\tabcolsep}{2.2pt}
\renewcommand{\arraystretch}{1.11}
\begin{tabular*}{\textwidth}{@{\extracolsep{\fill}}lccccccccccc@{}}
\toprule
\multirow{2}{*}{Policy} & \multirow{2}{*}{\makecell{Design\\cost}} & \multirow{2}{*}{\makecell{Repair\\stock}}
& \multicolumn{3}{c}{Baseline (\(1.00\))} & \multicolumn{3}{c}{Severe (\(1.20\))} & \multicolumn{3}{c}{Extreme (\(1.30\))} \\
\cmidrule(lr){4-6}\cmidrule(lr){7-9}\cmidrule(lr){10-12}
& & & \makecell{Mean\\rec.} & \makecell{90\%\\tail} & \makecell{Fill\\rate}
& \makecell{90\%\\tail} & \makecell{Fill\\rate} & \makecell{Crit.\\short.}
& \makecell{90\%\\tail} & \makecell{Fill\\rate} & \makecell{Crit.\\short.} \\
\midrule
DN           & 204.7 & 0.0  & 905.1 & 2126.0 & 91.4\% & 3492.2 & 76.4\% & 22.8 & 4664.2 & 70.1\% & 134.9 \\
MS           & 212.8 & 0.0  & 698.7 & 1814.1 & 95.9\% & 3226.5 & 82.4\% & 22.8 & 4511.7 & 75.5\% & 134.9 \\
SP           & 249.2 & 4.2  & 512.5 & 967.9  & 99.8\% & 2481.6 & 97.7\% & 0.8  & 4007.4 & 93.5\% & 51.6  \\
Proposed RSO & 259.6 & 10.9 & 502.2 & 895.5  & 99.9\% & 2303.7 & 98.0\% & 0.0  & 3727.2 & 93.9\% & 0.9   \\
Pooled RO    & 329.3 & 56.6 & 479.9 & 677.0  & 99.9\% & 1759.2 & 98.5\% & 0.0  & 2800.6 & 95.2\% & 0.0   \\
\bottomrule
\end{tabular*}
\begin{tablenotes}[flushleft]
\scriptsize
\item \textit{Notes.} Mean rec.\ and \(90\%\) tail denote mean and worst-decile recourse costs; Crit.\ short.\ reports severe-level critical-node shortage cost (zero for all policies at Baseline). Committed first-stage designs \((x,I^0,R^0)\) stay fixed across all stress rungs.
\end{tablenotes}
\end{threeparttable}
\end{table}

Even under Baseline conditions, where every policy satisfies critical-node demand in full, first-stage preparedness choices sharply separate aggregate service and tail recourse. On the primary B24 instance in Table~\ref{tab:oos}, Proposed RSO commits a first-stage design cost of \(259.6\)---a \(26.8\%\) single-instance premium above DN (\(204.7\)) and \(22.0\%\) above MS (\(212.8\))---together with \(10.9\) units of prepositioned repair stock (versus zero under DN and MS), while remaining substantially below Pooled RO (\(329.3\), a \(60.8\%\) premium over DN backed by \(56.6\) repair units, more than five times the Proposed RSO stock). In return, Proposed RSO cuts baseline mean recourse by \(44.5\%\) relative to DN, from \(905.1\) down to \(502.2\), and lowers baseline \(90\%\) tail recourse by \(57.9\%\), from \(2126.0\) to \(895.5\) (a ratio of \(0.42\), versus \(0.32\) under Pooled RO). Aggregate shortage penalty cost drops by \(98.0\%\), from \(487.1\) under DN and \(243.3\) under MS to \(9.9\), raising the aggregate fill rate from \(91.4\%\) and \(95.9\%\) to \(99.9\%\). Across all five policies, post-restoration ground service already delivers \(24.9\%\)--\(27.3\%\) of total baseline demand, confirming that staged road recovery contributes materially even before stress multipliers are applied.

As operating conditions deteriorate across the five rungs from Baseline (\(1.00\)) through Mild (\(1.05\)) and Medium (\(1.10\)) to Severe (\(1.20\)) and Extreme (\(1.30\)), the performance gap widens dramatically (Figure~\ref{fig:robustness} and Table~\ref{tab:app_worsening_ext}). Under-prepared policies lose service steeply: DN's fill rate drops by \(21.3\) percentage points, from \(91.4\%\) to \(70.1\%\), and MS's falls by \(20.4\) percentage points, from \(95.9\%\) to \(75.5\%\), while aggregate shortage penalty costs surge from \(487.1\) to \(2094.4\) under DN and from \(243.3\) to \(1733.0\) under MS. Proposed RSO degrades far more gradually, losing only \(5.9\) percentage points of fill rate (from \(99.9\%\) to \(93.9\%\)) and keeping shortage penalty costs roughly \(77\%\)--\(98\%\) below DN across all five rungs, rising only from \(9.9\) to \(474.0\). Consistent with our balanced framing, we do not claim a slower absolute tail-growth rate for Proposed RSO, since under-prepared designs eventually saturate on shortage penalties; the supported empirical advantage is a strictly lower tail-recourse level at every stress setting paired with dramatically smaller service degradation.

A sharp nonlinear inflection appears between Medium (\(1.10\)) and Severe (\(1.20\))--Extreme (\(1.30\)) in critical-node protection. Because high priority penalties protect critical nodes ahead of non-critical demand, critical fill remains near saturation at Mild and Medium, so vulnerability surfaces in severe-level critical shortage cost: DN and MS jump to \(22.8\) at Severe and \(134.9\) at Extreme, whereas Proposed RSO holds severe critical shortage at \(0.0\) through Severe and \(0.9\) at Extreme. The stochastic counterpart SP sits consistently between the non-robust baselines and Proposed RSO. Although SP tracks Proposed RSO closely at Baseline in fill rate (\(99.8\%\) vs.\ \(99.9\%\)), its smaller repair stock (\(4.2\) vs.\ \(10.9\) units) leaves it persistently exposed across the ladder: its \(90\%\) tail recourse climbs from \(967.9\) to \(4007.4\) compared with \(895.5\) to \(3727.2\) under Proposed RSO, its severe-level tail recourse rises from \(1316.9\) to \(5243.5\) versus \(1204.2\) to \(4866.3\), its external emergency repair reliance stays higher on every rung (from \(4.0\%\) to \(19.6\%\) versus \(3.3\%\) to \(18.1\%\) in Figure~\ref{fig:robustness}(d)), and its severe critical shortage cost jumps to \(51.6\) at Extreme versus \(0.9\) under Proposed RSO. Pooled RO achieves the lowest tail recourse and lowest external repair reliance across all settings, but only by committing the largest first-stage expenditure, confirming its role as a high-conservatism upper boundary.

\begin{figure}[!t]
\centering
\includegraphics[width=\textwidth]{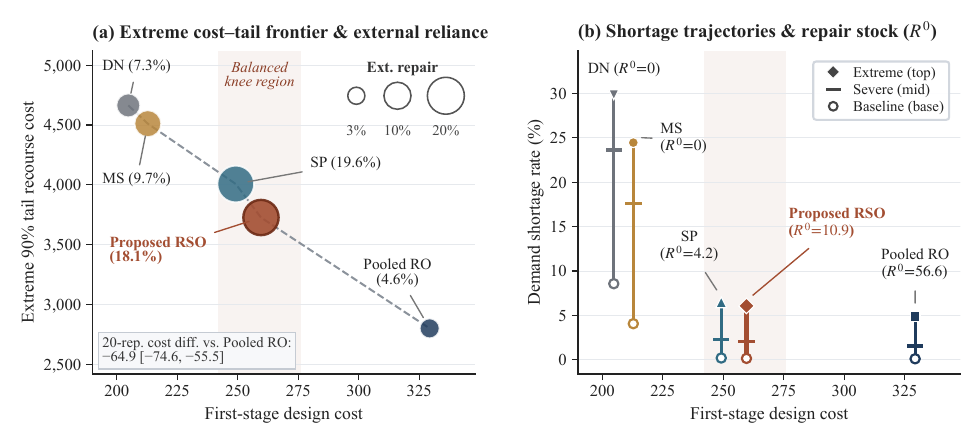}
\caption{Cost--service--reliance trade-off on B24: (a)~extreme cost--tail frontier (bubble size encodes external-repair reliance; shaded band marks the balanced knee region); and (b)~multi-rung demand-shortage trajectories from Baseline to Extreme annotated with prepositioned repair stock \(R^0\).}
\label{fig:tradeoff}
\end{figure}

\begin{figure}[!t]
\centering
\includegraphics[width=\textwidth]{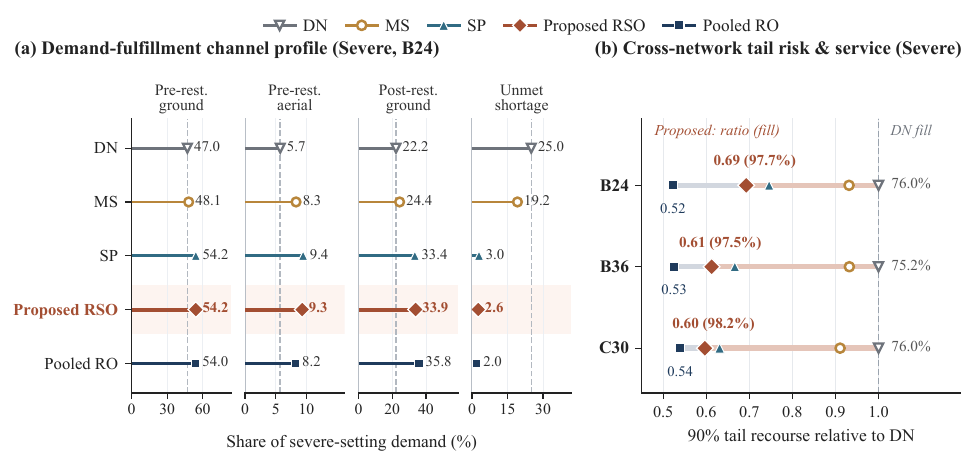}
\caption{Severe-setting fulfillment mechanism and cross-network robustness: (a)~four-channel demand-fulfillment profile under the Severe setting on B24 (shares of severe-setting demand across pre-restoration ground, pre-restoration aerial, post-restoration ground, and unmet shortage; dashed lines mark DN); and (b)~cross-network severe-setting \(90\%\) tail-recourse ratio (vs.\ DN) and fill rate across B24, B36, and C30.}
\label{fig:composition}
\end{figure}

Figures~\ref{fig:tradeoff} and~\ref{fig:composition}(a) illuminate the economic frontier and physical delivery mechanism behind these outcomes. In Figure~\ref{fig:tradeoff}(a), DN and MS cluster in the low-preparedness, high-tail region, Pooled RO occupies the low-tail, high-budget extreme, and Proposed RSO sits squarely within the shaded knee region where marginal preparedness outlays yield the steepest tail-risk reduction. Panel~(b) shows how modest upfront repair stocking (\(R^0=10.9\) units) flattens multi-rung shortage trajectories relative to zero-stock DN and MS and outperforms SP's lighter buffer (\(4.2\) units) under severe stress. The four-channel fulfillment profile under the Severe setting on B24 (Figure~\ref{fig:composition}(a)) directly reveals the operational mechanism: whereas DN and MS leave \(25.0\%\) and \(19.2\%\) of severe-setting demand unmet, Proposed RSO and Pooled RO convert nearly all of that potential shortfall into post-restoration ground throughput (\(33.9\%\) and \(35.8\%\) of total demand, respectively) rather than depending exclusively on capacity-limited pre-restoration aerial bypass.

\begin{figure}[!t]
\centering
\includegraphics[width=\textwidth]{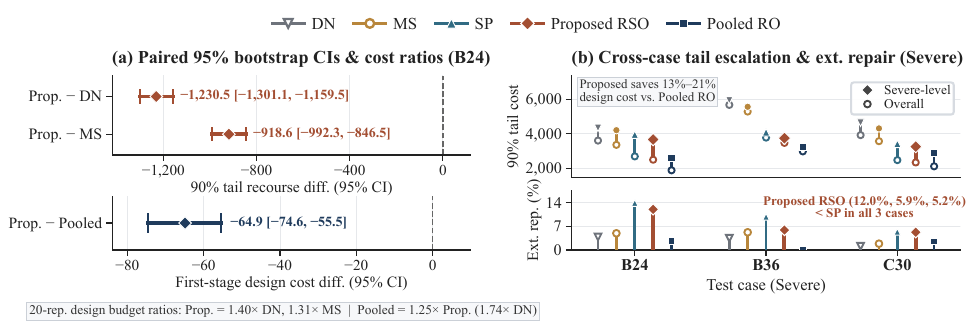}
\caption{Paired statistical tests and cross-case severe-setting tail escalation: (a)~B24 \(95\%\) paired bootstrap confidence intervals and \(20\)-replication design-cost ratios; and (b)~overall-to-severe \(90\%\) tail recourse escalation and external emergency repair reliance across B24, B36, and C30.}
\label{fig:paired_tail}
\end{figure}

To confirm that these differences are not single-instance or Monte Carlo artifacts, Table~\ref{tab:paired_premium} and Figure~\ref{fig:paired_tail}(a) report paired statistical tests at two observation levels on B24. At the realization level across \(1{,}000\) common baseline held-out realizations (Panel~A), pairing eliminates simulation variance and confirms that Proposed RSO cuts \(90\%\) tail recourse by \(1230.5\) relative to DN (95\% bootstrap CI \([-1301.1,\,-1159.5]\)) and by \(918.6\) relative to MS (95\% CI \([-992.3,\,-846.5]\)), with both intervals strictly below zero. At the replication level across \(20\) independently resampled B24 instances (Panels~A and~B), Proposed RSO saves \(64.9\) in first-stage design cost relative to Pooled RO (95\% CI \([-74.6,\,-55.5]\)). Across those \(20\) replications, Proposed RSO commits \(1.40\times\) the first-stage budget of DN (\(+39.9\%\) mean premium) and \(1.31\times\) that of MS (\(+30.5\%\)), corroborating the single-instance ordering in Table~\ref{tab:oos}, whereas Pooled RO requires a further \(24.7\%\) premium above Proposed RSO (\(1.74\times\) DN, or \(+74.4\%\)).

\begin{table}[!ht]
\centering
\footnotesize
\begin{threeparttable}
\caption{Paired statistical comparisons and replication-mean preparedness premiums on case B24.}
\label{tab:paired_premium}
\setlength{\tabcolsep}{5pt}
\renewcommand{\arraystretch}{1.11}
\begin{tabular*}{\textwidth}{@{\extracolsep{\fill}}llcc@{}}
\toprule
\multicolumn{4}{@{}l}{\textit{Panel A: Paired differences and \(95\%\) bootstrap confidence intervals}} \\
\midrule
Comparison & Metric & Mean paired difference & 95\% CI \\
\midrule
Proposed RSO vs.\ DN        & 90\% tail recourse & \(-1230.5\) & \([-1301.1,\ -1159.5]\) \\
Proposed RSO vs.\ MS        & 90\% tail recourse & \(-918.6\)  & \([-992.3,\ -846.5]\) \\
Proposed RSO vs.\ Pooled RO & Design cost        & \(-64.9\)   & \([-74.6,\ -55.5]\) \\
\midrule
\multicolumn{4}{@{}l}{\textit{Panel B: Replication-mean first-stage design-cost ratios and premiums (\(20\) resampled instances)}} \\
\midrule
Comparison & First-stage budget ratio & Mean premium & Replications \\
\midrule
Proposed RSO over DN        & 1.40 & \(+39.9\%\) & 20 \\
Proposed RSO over MS        & 1.31 & \(+30.5\%\) & 20 \\
Pooled RO over Proposed RSO & 1.25 & \(+24.7\%\) & 20 \\
Pooled RO over DN           & 1.74 & \(+74.4\%\) & 20 \\
\bottomrule
\end{tabular*}
\begin{tablenotes}[flushleft]
\scriptsize
\item \textit{Notes.} In Panel~A, tail-recourse differences are paired realization by realization at the baseline setting (\(1{,}000\) held-out realizations), whereas design-cost differences are paired replication by replication across \(20\) resampled B24 instances.
\end{tablenotes}
\end{threeparttable}
\end{table}

Table~\ref{tab:cross_class_main}, together with Figures~\ref{fig:composition}(b) and~\ref{fig:paired_tail}(b), tests whether these policy rankings generalize across larger and structurally distinct disrupted road topologies (B24, B36, and C30) on an independent sample of \(500\) held-out realizations per case under the Severe setting. The five-policy ordering persists identically across every topology and metric. Relative to DN, Proposed RSO cuts severe-setting \(90\%\) tail recourse to \(0.69\) on B24 (\(2495.8\) vs.\ \(3602.8\)), \(0.61\) on the larger \(102\)-arc multi-gateway network B36 (\(3470.7\) vs.\ \(5666.3\)), and \(0.60\) on the \(86\)-arc regional network C30 (\(2338.2\) vs.\ \(3917.8\)), showing that the relative tail-protection gain actually strengthens on larger networks where corridor bottlenecks compound. Simultaneously, Proposed RSO sustains aggregate fill rates of \(97.7\%\), \(97.5\%\), and \(98.2\%\) (versus \(75.2\%\)--\(76.0\%\) under DN and \(81.4\%\)--\(82.2\%\) under MS) while maintaining \(100\%\) critical-node service on all three topologies.

\begin{table}[!t]
\centering
\footnotesize
\begin{threeparttable}
\caption{Cross-case policy comparison under the severe setting (evaluated on \(500\) held-out realizations per case).}
\label{tab:cross_class_main}
\setlength{\tabcolsep}{4pt}
\renewcommand{\arraystretch}{1.10}
\begin{tabular*}{\textwidth}{@{\extracolsep{\fill}}llcccccc@{}}
\toprule
Case & Policy & \makecell{Design\\cost} & \makecell{90\% tail\\recourse} & \makecell{Tail\\vs.\ DN} & \makecell{Severe tail\\recourse} & \makecell{Fill\\rate} & \makecell{External\\repair} \\
\midrule
\multirow{5}{*}{B24}
 & DN           & 204.7 & 3602.8 & 1.00 & 4339.9 & 76.0\% & 3.8\% \\
 & MS           & 212.8 & 3356.0 & 0.93 & 4204.6 & 82.0\% & 4.9\% \\
 & SP           & 249.2 & 2687.8 & 0.75 & 3948.9 & 97.4\% & 13.9\% \\
 & Proposed RSO & 259.6 & 2495.8 & 0.69 & 3661.9 & 97.7\% & 12.0\% \\
 & Pooled RO    & 329.3 & 1883.1 & 0.52 & 2590.0 & 98.3\% & 2.7\% \\
\midrule
\multirow{5}{*}{B36}
 & DN           & 293.9 & 5666.3 & 1.00 & 5932.8 & 75.2\% & 3.5\% \\
 & MS           & 305.9 & 5282.4 & 0.93 & 5556.4 & 81.4\% & 5.2\% \\
 & SP           & 404.0 & 3776.3 & 0.67 & 4083.4 & 97.3\% & 9.8\% \\
 & Proposed RSO & 432.1 & 3470.7 & 0.61 & 3741.4 & 97.5\% & 5.9\% \\
 & Pooled RO    & 513.1 & 2977.4 & 0.53 & 3219.4 & 97.6\% & 0.1\% \\
\midrule
\multirow{5}{*}{C30}
 & DN           & 230.1 & 3917.8 & 1.00 & 4634.5 & 76.0\% & 1.1\% \\
 & MS           & 239.7 & 3568.0 & 0.91 & 4308.1 & 82.2\% & 1.8\% \\
 & SP           & 272.4 & 2472.5 & 0.63 & 3413.6 & 97.9\% & 5.4\% \\
 & Proposed RSO & 279.5 & 2338.2 & 0.60 & 3254.2 & 98.2\% & 5.2\% \\
 & Pooled RO    & 320.2 & 2113.9 & 0.54 & 2884.1 & 98.4\% & 2.5\% \\
\bottomrule
\end{tabular*}
\begin{tablenotes}[flushleft]
\scriptsize
\item \textit{Notes.} Each entry averages \(500\) independent held-out realizations for the corresponding case under the Severe setting (multiplier \(1.20\) in Table~\ref{tab:calib_params}).
\end{tablenotes}
\end{threeparttable}
\end{table}

Comparing Proposed RSO against SP and Pooled RO in Table~\ref{tab:cross_class_main} and Figure~\ref{fig:paired_tail}(b) highlights two further cross-topology patterns. First, Proposed RSO consistently saves \(12.7\%\)--\(21.2\%\) in first-stage design cost below Pooled RO (\(259.6\) vs.\ \(329.3\) on B24, \(432.1\) vs.\ \(513.1\) on B36, and \(279.5\) vs.\ \(320.2\) on C30) while delivering fill rates within \(0.1\)--\(0.6\) percentage points of Pooled RO. Second, Proposed RSO outperforms SP simultaneously on overall \(90\%\) tail recourse, severe-level \(90\%\) tail recourse, fill rate, and external emergency repair reliance on every single topology: the reduction in external emergency repair reliance is sharpest on the dense multi-gateway network B36 (\(5.9\%\) vs.\ \(9.8\%\), a \(3.9\)-percentage-point reduction), alongside consistent gains on B24 (\(12.0\%\) vs.\ \(13.9\%\)) and C30 (\(5.2\%\) vs.\ \(5.4\%\)). Because C30 has fewer restorable bottlenecks per demand cluster and greater alternative routing diversity than B24, it exhibits the lowest tail-recourse ratio (\(0.60\)), highest fill rate (\(98.2\%\)), and lowest external-repair dependence (\(5.2\%\)) under Proposed RSO.

\subsection{Structural diagnostics of staged restoration}
\label{subsec:structural_diag}

To test whether the staged-restoration mechanics of Sections~\ref{subsubsec:layer2} and~\ref{subsubsec:layer3} are operationally essential, three controlled diagnostic variants are evaluated on the identical committed Proposed RSO first-layer design over the \(1{,}000\) baseline held-out realizations of B24: a No-causality relaxation permitting post-restoration road capacity from \eqref{eq:cap1rest} to be used during Layer~2 prior to repair execution (relaxing \eqref{eq:cap0}); a No-conservation relaxation lifting node-level material balance \eqref{eq:nodecons} so staged repair inventory can be counted simultaneously across multiple incident links; and a No-external-resource restriction removing bounded external emergency repair \eqref{eq:gcap} (\(\bar g_e=0\)). These variants serve strictly as physical-mechanism diagnostics rather than competing policies. Two physical-feasibility ratios quantify the resulting operational violations. Letting \(L_e = \sum_{p\in\mathcal K} f^0_{ep} + r_e\) denote the pre-restoration ground arc load, the early-use violation ratio (\(\mathrm{EUV}\)) measures the share of pre-restoration ground flow exceeding surviving road capacity \(Q^0_e a_e(\omega)\):
\begin{equation}
\mathrm{EUV}
= \frac{\displaystyle\sum_{e\in E_R}\max\bigl\{0,\ L_e - Q^0_e a_e(\omega)\bigr\}}
       {\displaystyle\sum_{e\in E_R} L_e + \sum_{e\in A\setminus E_R}\sum_{p\in\mathcal K} f^0_{ep}},
\label{eq:euv}
\end{equation}
and the repair-material overuse ratio (\(\mathrm{RMO}\)), measuring the fraction of assigned repair material drawn beyond staged node stock \(b_v\) (with both ratios taken as zero whenever the denominator vanishes), is defined by
\begin{equation}
\mathrm{RMO}
= \min\left\{1,\ \frac{\displaystyle\sum_{v\in V}\max\bigl\{0,\ \sum_{e\in\Delta(v)} z_{ve} - b_v\bigr\}}
                      {\displaystyle\sum_{v\in V}\sum_{e\in\Delta(v)} z_{ve}}\right\}.
\label{eq:rmo}
\end{equation}

\begin{table}[!ht]
\centering
\footnotesize
\begin{threeparttable}
\caption{Structural diagnostics of staged restoration on B24 (evaluated on \(1{,}000\) baseline held-out realizations).}
\label{tab:structural}
\setlength{\tabcolsep}{4.5pt}
\renewcommand{\arraystretch}{1.11}
\begin{tabular*}{\textwidth}{@{\extracolsep{\fill}}lcccccc@{}}
\toprule
Variant & \makecell{Apparent\\recourse} & \makecell{Early-use\\violation} & \makecell{Repair\\overuse} & \makecell{Fill\\rate} & \makecell{Post-rest.\\share} & \makecell{External\\repair} \\
\midrule
Proposed model             & 502.2 & 0.0\%  & 0.0\%  & 99.9\% & 26.3\% & 3.3\% \\
No-causality relaxation    & 480.0 & 8.4\%  & 0.0\%  & 99.9\% & 16.8\% & 0.0\% \\
No-conservation relaxation & 482.0 & 0.0\%  & 35.9\% & 99.9\% & 27.3\% & 0.0\% \\
No-external-resource       & 547.3 & 0.0\%  & 0.0\%  & 98.9\% & 25.8\% & 0.0\% \\
\bottomrule
\end{tabular*}
\begin{tablenotes}[flushleft]
\scriptsize
\item \textit{Notes.} All four variants evaluate the identical committed Proposed RSO first-layer design \((x,I^0,R^0)\) on the same \(1{,}000\) baseline held-out realizations of B24.
\end{tablenotes}
\end{threeparttable}
\end{table}

As Table~\ref{tab:structural} demonstrates, the lower apparent recourse costs of the No-causality (\(480.0\)) and No-conservation (\(482.0\)) relaxations relative to the proposed model (\(502.2\)) reflect physical infeasibility rather than genuine operational efficiency, directly illustrating the overstatement of early relief access highlighted in Section~\ref{sec:intro}. Permitting post-restoration capacity to carry pre-restoration flow produces an \(8.4\%\) early-use violation while artificially shrinking the post-restoration delivery share from \(26.3\%\) to \(16.8\%\), because the relaxed schedule cannibalizes not-yet-restored capacity to disguise early corridor congestion and eliminate all external repair usage (\(3.3\% \to 0.0\%\)). Conversely, lifting node-level material balance allows multiple competing damaged links incident to the same staging node to draw simultaneously on the same physical stock \(b_v\), generating a \(35.9\%\) repair-material overuse, inflating the post-restoration share slightly to \(27.3\%\), and again masking external-repair needs down to \(0.0\%\).

The feasible No-external-resource variant moves in the opposite direction and isolates the operational role of bounded contingency capacity \eqref{eq:gcap}. Removing external emergency repair preserves zero early-use violation and zero repair overuse, yet increases realized mean recourse by \(9.0\%\) (\(502.2 \to 547.3\)), lowers aggregate fill rate by one full percentage point (\(99.9\% \to 98.9\%\)), and slightly reduces post-restoration throughput (\(26.3\% \to 25.8\%\)) when localized residual damage exceeds staged node inventory. Only the full proposed model achieves zero early-use violation and zero repair overuse while sustaining a \(26.3\%\) post-restoration ground service share backed by physically staged, conserved repair stock and a modest \(3.3\%\) contingency repair margin.

\subsection{Operational sensitivity and managerial insights}
\label{subsec:param_sensitivity}

\begin{figure}[!t]
\centering
\includegraphics[width=\textwidth]{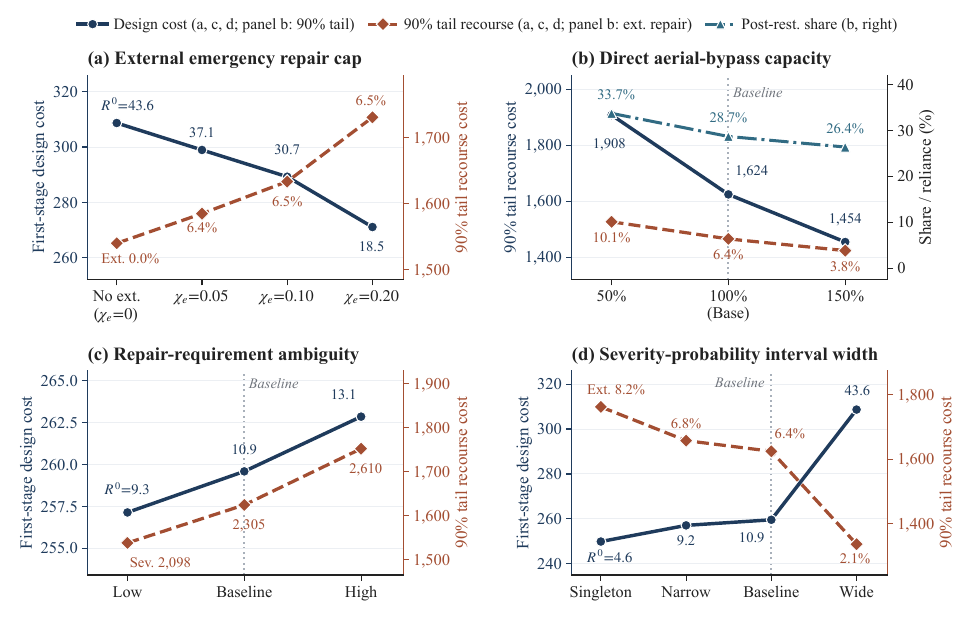}
\caption{Operational sensitivity of Proposed RSO on B24 (Medium setting, annotated with prepositioned repair stock \(R^0\)): (a)~external emergency repair cap; (b)~direct aerial-bypass capacity with post-restoration ground share and external-repair reliance; (c)~repair-requirement ambiguity; and (d)~severity-probability interval width.}
\label{fig:sensitivity}
\end{figure}

\begin{figure}[!ht]
\centering
\includegraphics[width=\textwidth]{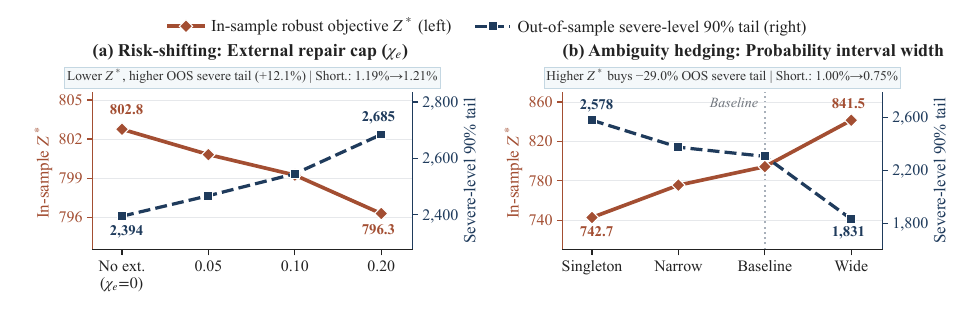}
\caption{In-sample robust objective \(Z^\star\) versus out-of-sample severe-level \(90\%\) tail recourse and shortage rate on B24 (Medium setting, \(500\) held-out realizations): (a)~risk-shifting under relaxed external emergency repair caps \(\chi_e\); and (b)~ambiguity hedging under wider severity-probability intervals.}
\label{fig:insample_oos}
\end{figure}

To translate model mechanics into practical preparedness guidance, we vary four operational levers on B24: the external emergency repair cap ratio \(\chi_e\), direct aerial-bypass capacity, repair-requirement ambiguity, and the width of the severity-probability ambiguity interval \(\Pi\). Under each parameter configuration, Proposed RSO is re-solved to optimality and evaluated on \(500\) independent held-out realizations at the Medium stress setting (\(1.10\)). Table~\ref{tab:param_sensitivity} consolidates both in-sample optimization outputs (\(Z^\star\), design cost, and repair stock) and out-of-sample performance metrics (overall and severe-level \(90\%\) tail recourse, shortage rate, post-restoration share, and external repair reliance). Figure~\ref{fig:sensitivity} visualizes the four first-stage-versus-tail trade-offs, and Figure~\ref{fig:insample_oos} isolates the two levers that exhibit contrasting in-sample objective versus out-of-sample severe-tail trajectories.

\begin{table}[!t]
\centering
\footnotesize
\begin{threeparttable}
\caption{Operational sensitivity and robustness trends on B24 (evaluated on \(500\) held-out realizations at the Medium setting).}
\label{tab:param_sensitivity}
\setlength{\tabcolsep}{3pt}
\renewcommand{\arraystretch}{1.10}
\begin{tabular*}{\textwidth}{@{\extracolsep{\fill}}llcccccccc@{}}
\toprule
Lever & Setting & \makecell{Robust\\obj.\ \(Z^\star\)} & \makecell{Design\\cost} & \makecell{Repair\\stock} & \makecell{90\% tail\\recourse} & \makecell{Severe tail\\recourse} & \makecell{Short.\\rate} & \makecell{Post-rest.\\share} & \makecell{Ext.\\repair} \\
\midrule
\multicolumn{2}{@{}l}{Baseline design} & 794.4 & 259.6 & 10.9 & 1624.5 & 2305.1 & 0.84\% & 28.7\% & 6.4\% \\
\midrule
\multirow{4}{*}{\makecell[l]{External\\repair cap}}
 & No external      & 802.8 & 308.7 & 43.6 & 1540.1 & 2393.9 & 1.19\% & 30.3\% & 0.0\% \\
 & \(\chi_e=0.05\)  & 800.8 & 298.9 & 37.1 & 1585.1 & 2466.7 & 1.20\% & 30.2\% & 6.4\% \\
 & \(\chi_e=0.10\)  & 799.2 & 289.3 & 30.7 & 1633.7 & 2544.9 & 1.21\% & 30.1\% & 6.5\% \\
 & \(\chi_e=0.20\)  & 796.3 & 271.0 & 18.5 & 1731.1 & 2684.6 & 1.21\% & 29.1\% & 6.5\% \\
\midrule
\multirow{2}{*}{\makecell[l]{Aerial\\bypass}}
 & 50\%  & 814.2 & 263.2 & 13.3 & 1907.9 & 2842.4 & 1.20\% & 33.7\% & 10.1\% \\
 & 150\% & 776.7 & 257.9 & 9.8  & 1454.4 & 1973.7 & 0.73\% & 26.4\% & 3.8\% \\
\midrule
\multirow{2}{*}{\makecell[l]{Repair\\ambiguity}}
 & Low  & 785.8 & 257.1 & 9.3  & 1538.0 & 2098.3 & 0.76\% & 28.7\% & 5.7\% \\
 & High & 805.8 & 262.9 & 13.1 & 1752.4 & 2610.3 & 1.00\% & 28.6\% & 6.9\% \\
\midrule
\multirow{3}{*}{\makecell[l]{Support\\width}}
 & Singleton & 742.7 & 249.9 & 4.6  & 1762.3 & 2578.3 & 1.00\% & 28.4\% & 8.2\% \\
 & Narrow    & 775.5 & 257.1 & 9.2  & 1657.5 & 2374.2 & 0.88\% & 28.6\% & 6.8\% \\
 & Wide      & 841.5 & 308.6 & 43.6 & 1335.8 & 1830.7 & 0.75\% & 30.6\% & 2.1\% \\
\bottomrule
\end{tabular*}
\begin{tablenotes}[flushleft]
\scriptsize
\item \textit{Notes.} Each setting is re-solved under Proposed RSO and evaluated on \(500\) held-out realizations at the Medium stress setting; hence the Baseline design row reports Medium-setting tail recourse (\(1624.5\)) rather than the Baseline-setting value in Table~\ref{tab:oos}.
\end{tablenotes}
\end{threeparttable}
\end{table}

Examining the four panels of Table~\ref{tab:param_sensitivity} and Figure~\ref{fig:sensitivity} reveals distinct structural trade-offs across planning levers. First, tightening or relaxing the external emergency repair cap \(\chi_e\) behaves as a risk-shifting substitution rather than a uniform efficiency lever (Figures~\ref{fig:sensitivity}(a) and~\ref{fig:insample_oos}(a)). Raising \(\chi_e\) from \(0\) (No external) to \(0.20\) allows the optimizer to replace \(57.5\%\) of prepositioned repair inventory, reducing repair stock from \(43.6\) to \(18.5\) units, cutting first-stage design cost by \(12.2\%\) (from \(308.7\) to \(271.0\)), and lowering the in-sample robust objective \(Z^\star\) monotonically from \(802.8\) to \(796.3\). Under out-of-sample stress, however, overall \(90\%\) tail recourse climbs by \(12.4\%\), from \(1540.1\) to \(1731.1\), while severe-level \(90\%\) tail recourse rises by \(12.1\%\), from \(2393.9\) to \(2684.6\). Over the same range, post-restoration ground share slips from \(30.3\%\) to \(29.1\%\) and the shortage rate edges up from \(1.19\%\) to \(1.21\%\) as the lightly stocked network exhausts emergency quotas. Comparing this range against the baseline design (\(\chi_e=0.40\), carrying \(10.9\) repair units) confirms that contingency contracting cannot substitute cleanly for physical material readiness under severe stress.

Second, direct aerial-bypass capacity delivers aligned in-sample and out-of-sample improvements while reshaping the balance between air and ground delivery (Figure~\ref{fig:sensitivity}(b)). Expanding aerial-bypass capacity from \(50\%\) to \(150\%\) of baseline lowers \(Z^\star\) by \(4.6\%\) (from \(814.2\) to \(776.7\)) while trimming design cost from \(263.2\) to \(257.9\) and repair stock from \(13.3\) to \(9.8\) units. Out of sample, overall \(90\%\) tail recourse falls by \(23.8\%\) (from \(1907.9\) to \(1454.4\)), severe-level tail recourse drops by \(30.6\%\) (from \(2842.4\) to \(1973.7\)), the shortage rate declines from \(1.20\%\) to \(0.73\%\), and external repair reliance falls from \(10.1\%\) to \(3.8\%\). Simultaneously, post-restoration ground share declines from \(33.7\%\) to \(26.4\%\), confirming that expanded aerial reach partially substitutes for ground recovery on isolated links while remaining too capacity-constrained to replace bulk corridor restoration.

Third, increasing repair-requirement ambiguity from Low to High (Figure~\ref{fig:sensitivity}(c)) pushes in-sample and out-of-sample risk upward in tandem. The robust objective \(Z^\star\) increases by \(2.5\%\) (from \(785.8\) to \(805.8\)) and the model expands prepositioned repair stock by \(41.2\%\), from \(9.3\) to \(13.1\) units (lifting design cost from \(257.1\) to \(262.9\)). Even with that added buffer, heavier residual repair uncertainty drives overall \(90\%\) tail recourse up by \(13.9\%\) (from \(1538.0\) to \(1752.4\)) and severe-level tail recourse up by \(24.4\%\) (from \(2098.3\) to \(2610.3\)), while raising shortage from \(0.76\%\) to \(1.00\%\) and external repair reliance from \(5.7\%\) to \(6.9\%\); sizing stock against nominal averages therefore leaves bottlenecks under-protected.

Fourth, widening the severity-probability ambiguity interval \(\Pi\) acts as the exact mirror image of relaxing external repair caps (Figures~\ref{fig:sensitivity}(d) and~\ref{fig:insample_oos}(b)). Moving from a point-probability Singleton support to the Wide interval raises the in-sample objective \(Z^\star\) by \(13.3\%\) (from \(742.7\) to \(841.5\)) and increases first-stage design cost by \(23.5\%\) (from \(249.9\) to \(308.6\)) through a ninefold expansion of prepositioned repair stock from \(4.6\) to \(43.6\) units. Out of sample, however, that upfront commitment pays back substantially: overall \(90\%\) tail recourse drops by \(24.2\%\) (from \(1762.3\) to \(1335.8\)), severe-level \(90\%\) tail recourse falls by \(29.0\%\) (from \(2578.3\) to \(1830.7\)), shortage declines from \(1.00\%\) to \(0.75\%\), post-restoration ground share rises from \(28.4\%\) to \(30.6\%\), and external repair reliance falls by nearly three-quarters from \(8.2\%\) to \(2.1\%\). Viewed side by side, Figure~\ref{fig:insample_oos}(a) and~(b) reveal two opposite uses of essentially the same preparedness budget (\(308.7\) under No external versus \(308.6\) under Wide): upfront savings obtained by enlarging emergency contracting quotas reappear as severe out-of-sample tail risk, whereas additional commitment induced by wider probability ambiguity directly converts budget into sustained severe-condition service continuity.

Taken together, the empirical findings offer four practical planning principles for emergency transportation agencies. First, road restoration should be planned as a staged physical capability rather than an ex-post option: because node-level material balance exposes competition among damaged corridors sharing staging points, agencies should preposition repair stock at central hubs serving multiple bottleneck links and size reserves against severe residual damage rather than nominal averages. Second, contracted external emergency repair should remain strictly capped as a costly contingency buffer rather than serving as a budget substitute that crowds out physical prepositioning. Third, direct aerial-bypass capacity is best reserved for immediate access to road-isolated critical facilities during the pre-restoration window while relying on restored ground corridors to move bulk relief volume. Fourth, tuning the severity-probability ambiguity interval provides a transparent policy dial between under-prepared mean-based plans and overly conservative pooled robust budgets, enabling planners to lock in near-complete critical-demand continuity across intensifying disaster stress at a moderate preparedness premium.

\section{Conclusions and Future Perspectives}
\label{sec:conclusion}

We study disaster-resilient relief transportation over disrupted road networks where damaged links can be partially restored during the response horizon. To capture the operational dependency between repair-resource accessibility and usable road capacity, we formulate a disaster-level robust stochastic optimization model that integrates pre-disaster depot activation and inventory prepositioning, pre-restoration relief dispatch and repair-material staging over surviving roads, decision-dependent road capacity restoration governed by node-level repair-material balance, bounded external emergency repair, and post-restoration relief delivery along a causal chronology. The uncertainty representation attaches fixed or interval probabilities to coarse disaster-severity classes while modeling conditional road disruptions, travel-time degradation, and residual repair requirements through finite discrete scenario sets aligned with the response timeline. Exploiting relatively complete recourse in the post-revelation stage and the scenario-pair-specific dual structure of its linear recourse subproblems, we develop an exact nested column-and-constraint generation algorithm that dynamically refines a restricted outer master with pair-specific optimality cuts or copied primal recourse blocks and guarantees optimality through complete scenario-set evaluation, accelerated by offline dominance screening, restoration cover inequalities, dual warm-starting, and adaptive separation schedules.

Computational experiments across disrupted-network test cases show that restored road capacity must be planned as a staged capability governed by material accessibility and node-level conservation. Relaxing restoration chronology or material conservation lowers apparent recourse only by anticipating unavailable pre-restoration capacity or counting the same staged repair stock across competing corridors. Structuring uncertainty by disaster-severity level balances preparedness investment against post-disaster risk between nominal or mean-severity plans and a pooled worst-case policy: with a moderate upfront commitment, the proposed design sustains critical service continuity, slows aggregate service degradation, and contains tail recourse across intensifying disruptions and varying network topologies, while keeping bounded external emergency repair and direct aerial bypass in complementary contingency roles rather than substituting for ground recovery preparedness.

We identify several directions for future research. Because our formulation aggregates post-disaster operations into pre- and post-restoration arc flows with direct aerial-bypass capacities, it is suited to rapid early-response resource allocation and corridor reopening after sudden-onset disasters. Over prolonged humanitarian operations spanning days or weeks, as field assessments continuously update infrastructure damage, relief demand, and resource availability, extending the model to multi-period or rolling-horizon formulations with time-expanded restoration scheduling and explicit repair-crew routing would allow restoration and distribution decisions to adapt sequentially to unfolding information. Where last-mile timing constraints are binding, refining direct aerial bypass to incorporate integrated truck--drone or helicopter sortie routing with delivery time windows is a natural operational extension. Combining historical regional hazard, traffic mobility, and infrastructure fragility records to construct statistically calibrated probability ambiguity sets and data-driven scenario generators---together with decomposition algorithms for robust stochastic formulations involving integer post-disaster recourse---also merits further investigation.

\par
\renewcommand{\bibfont}{\linespread{1.0}\fontsize{10pt}{12.10pt}\selectfont}
\setlength{\bibsep}{7.35pt plus 2.5pt minus 0pt}
\bibliographystyle{elsarticle-harv}
\bibliography{reference}

\setupSingleDocAppendix
\section{Mathematical Proofs and Block Matrix Details}
\label{app:proofs}

This appendix provides the formal proofs of the valid inequalities and reformulation results in Sections~\ref{subsec:rso_formulation} and~\ref{subsec:alg_enhancements}, together with the block matrix representation, eight-block dual multiplier mapping, and convergence proofs for Algorithm~\ref{alg:outer} in Section~\ref{sec:algorithm}.

\subsection{Proofs of Valid Inequalities and Reformulation Results}
\label{app:reformulation_proofs}

\begin{proposition}
\label{prop:cover}
For any fixed scenario pair \((\omega,\eta)\) with \(\omega\in\Omega\) and \(\eta\in\mathcal V_\omega\), and any subset \(B\subseteq E_R\), the restoration cover inequality \eqref{eq:coverineq} is satisfied by every feasible solution of the corresponding Layer~3 recourse block \eqref{eq:Zdef}.
\end{proposition}
\begin{proof}
For each \(e\in B\), \eqref{eq:reqarc} implies \(m_e(\omega,\eta) u_e \le \sum_{v\in R(e)} z_{ve} + g_e\). Summing over \(e\in B\) and regrouping by staging node yields
\[
\sum_{e\in B} m_e(\omega,\eta) u_e
\le
\sum_{v\in R(B)} \sum_{e\in \Delta(v)\cap B} z_{ve}
+
\sum_{e\in B} g_e.
\]
Since \(z_{ve}\ge 0\) by \eqref{eq:l3nonneg} and \(\Delta(v)\cap B\subseteq \Delta(v)\), node-level balance \eqref{eq:nodecons} gives \(\sum_{e\in\Delta(v)\cap B} z_{ve} \le b_v\) for all \(v\in R(B)\), establishing \eqref{eq:coverineq}.
\end{proof}

\begin{proposition}
\label{prop:inventoryreserve}
When the pre-restoration critical service floors \eqref{eq:firstwavefloor} are enforced, the inventory reserve inequality \eqref{eq:inventoryreserve} holds for every feasible solution of Problem~\(P_{\mathrm{RSO}}\).
\end{proposition}
\begin{proof}
Fix \(p\in\mathcal K\) and \(\omega\in\Omega\). Summing \eqref{eq:firstwavefloor} over \(j\in\mathcal C_p\) yields \(\sum_{j\in\mathcal C_p} D_{jp}^{0} \ge \sum_{j\in\mathcal C_p}\underline\beta_{jp} d_{jp}(\omega)\). Because Layer~2 operates prior to replenishment, summing \eqref{eq:del0} over \(j\in J\), canceling transshipment flows via \eqref{eq:mid0}, and applying depot release limits \eqref{eq:depot0} gives
\[
\sum_{j\in\mathcal C_p} D_{jp}^{0}
\le
\sum_{j\in J} D_{jp}^{0}
\le
\sum_{i\in I} I_{ip}^{0}.
\]
Taking the maximum over \(\omega\in\Omega\) gives \eqref{eq:inventoryreserve}.
\end{proof}

\begin{proposition}
\label{prop:probdual_app}
For any level-wise recourse vector \(\boldsymbol{\Theta}\in\mathbb R^{|\mathcal L|}\) and nonempty interval ambiguity set \(\Pi\) in \eqref{eq:prob_interval}, the worst-case expected recourse satisfies the linear-programming dual representation \eqref{eq:probdual}.
\end{proposition}
\begin{proof}
Under \eqref{eq:prob_interval}, evaluating \(\max_{\boldsymbol{\pi}\in\Pi}\sum_{\ell\in\mathcal L}\pi_\ell\Theta_\ell\) corresponds to the primal linear program
\begin{equation}
\max_{\boldsymbol{\pi}\ge 0}
\left\{
\boldsymbol{\Theta}^{\top}\boldsymbol{\pi} :
\mathbf 1^{\top}\boldsymbol{\pi} = 1,\;
\boldsymbol{\pi} \le \boldsymbol{\pi}^{\mathrm{up}},\;
-\boldsymbol{\pi} \le -\boldsymbol{\pi}^{\mathrm{lo}}
\right\}.
\label{eq:app_probdual_primal}
\end{equation}
Associating the free dual variable \(\chi\in\mathbb R\) with \(\mathbf 1^{\top}\boldsymbol{\pi}=1\), nonnegative multipliers \(\boldsymbol{\mu}^{+}\ge 0\) with \(\boldsymbol{\pi}\le\boldsymbol{\pi}^{\mathrm{up}}\), and nonnegative multipliers \(\boldsymbol{\mu}^{-}\ge 0\) with \(-\boldsymbol{\pi}\le-\boldsymbol{\pi}^{\mathrm{lo}}\) produces the dual program on the right-hand side of \eqref{eq:probdual}. Because \(\Pi\) is nonempty and compact, linear-programming strong duality guarantees identical finite optimal values.
\end{proof}

\begin{proposition}
\label{prop:event_DE_app}
Over the finite disruption scenario set \(\Omega\) and conditional restoration scenario sets \(\{\mathcal V_\omega\}_{\omega\in\Omega}\), Problem~\(P_{\mathrm{RSO}}\) in \eqref{eq:rso_main} is equivalent to the single-level deterministic equivalent \eqref{eq:rso_DE}. Moreover, for each \(\omega\in\Omega\), the epigraph family \eqref{eq:rso_DE_epi} is equivalent to imposing the pair-specific affine cuts \eqref{eq:innerbenderscut} over all \(\eta\in\mathcal V_\omega\) and all extreme points of \(\Lambda_{\omega,\eta}\) in \eqref{eq:dualfset}.
\end{proposition}
\begin{proof}
Fix \((x,I^0,R^0)\in X\). For each \(\omega=(\ell,r)\in\Omega\) and \(y^\omega\in Y(x,\omega)\), Proposition~\ref{prop:rso_extreme} implies \(\varphi_\omega \ge \Psi_\omega(x,y^\omega) \iff \varphi_\omega \ge \phi_\omega(x,y^\omega,\eta)\) for all \(\eta\in\mathcal V_\omega\), recovering \eqref{eq:rso_DE_epi}. By Remark~\ref{rem:rso_wellposed}, Proposition~\ref{prop:rcr}, strong duality \eqref{eq:abstractdual_affine}, and Proposition~\ref{prop:innercuts}, every fixed-pair epigraph constraint is equivalent to
\[
\varphi_\omega
\ge
\lambda^{\top}\bigl(h_\omega + T_\omega y^\omega + U_\omega x + V_\omega I^0\bigr),
\qquad
\forall \lambda\in\operatorname{ext}(\Lambda_{\omega,\eta}),\ \eta\in\mathcal V_\omega.
\]
Minimizing \(C_{2\omega}(y^\omega)+\varphi_\omega\) over \(y^\omega\in Y(x,\omega)\) attains \(Q_\omega(x)\) in \eqref{eq:rso_Qomega}. Constraints \eqref{eq:rso_DE_theta} enforce \(\theta_\ell = \Theta_\ell(x) = \max_{r\in\mathcal R_\ell} Q_{(\ell,r)}(x)\) at optimality, and applying Proposition~\ref{prop:probdual_app} yields \eqref{eq:rso_DE}.
\end{proof}

\subsection{Block Matrix Representation and Convergence Proofs}
\label{app:alg_proofs}

For a fixed disruption scenario \(\omega\in\Omega\), collecting Layer~2 variables as \(y=(f^0,q^0,r,b,\sigma)\) expresses \(Y(x,\omega)\) in \eqref{eq:Ydef} as \(Y(x,\omega)=\{y\ge 0:A_y y\ge b_y^\omega+B_y x\}\) (where \(B_y x\) abbreviates the linear dependence on \((x,I^0,R^0)\)). Grouping surviving road capacities \eqref{eq:cap0}, depot release limits \eqref{eq:depot0} (with transshipment conservation \eqref{eq:mid0} written as opposite inequality pairs), repair-material staging balance \eqref{eq:stagebal1}--\eqref{eq:sigma}, direct aerial bypass \eqref{eq:dr0}, and optional pre-restoration critical floors \eqref{eq:firstwavefloor} yields the five-block decomposition
\begin{equation}
A_y =
\begin{bmatrix}
-A^{\mathrm{cap}} \\
-A^{\mathrm{inv}} \\
A^{\mathrm{stage}} \\
-A^{\mathrm{air}} \\
A^{\mathrm{pre}}
\end{bmatrix},
\qquad
b_y^\omega =
\begin{bmatrix}
-Q^0 a(\omega) \\
0 \\
0 \\
0 \\
b^{\mathrm{pre},\omega}
\end{bmatrix},
\qquad
B_y x =
\begin{bmatrix}
0 \\
-I^0 \\
B^{\mathrm{stage}} R^0 \\
-Q^{\mathrm{dr},0} x \\
0
\end{bmatrix}.
\label{eq:Yblock_explicit}
\end{equation}
For a fixed scenario pair \((\omega,\eta)\) with \(\eta\in\mathcal V_\omega\), collecting Layer~3 variables as \(\xi=(u,z^{\mathrm{mat}},g,f^1,q^1,s)\) with cost vector \(c_{3,\omega,\eta}=(\kappa,0,\rho,c^{1,\omega,\eta},c^{\mathrm{dr},1},\varrho)\) from \eqref{eq:C3_oper} expresses \eqref{eq:Zdef} in the form \eqref{eq:abstractprimal_affine} as
\begin{equation}
\phi_\omega(x,y,\eta)
=
\min_{\xi\ge 0}
\left\{
c_{3,\omega,\eta}^{\top}\xi :
A_\xi^{\omega,\eta}\xi \ge b_\xi^\omega + T_\xi y + U_\xi x + V_\xi I^0
\right\},
\label{eq:Xiblock}
\end{equation}
where \(W_{\omega,\eta}\equiv A_\xi^{\omega,\eta}\) depends on \(\eta\) solely through the arc repair-requirement rows and \(V_\xi I^0\) captures first-layer relief stock entering through cumulative depot release \eqref{eq:depotcum} in standard \(\ge\) form:
\begin{align*}
\sum_{v\in R(e)} z_{ve} + g_e - m_e(\omega,\eta) u_e &\ge 0, && \forall e\in E_R, \\
-\sum_{e\in\delta^+(i)} f_{ep}^1 - \sum_{j\in J} q_{ijp}^1 &\ge -\bigl(I_{ip}^0 - O_{ip}^{0,\omega}\bigr), && \forall i\in I,\ p\in\mathcal K.
\end{align*}

Partitioning the dual multipliers of \eqref{eq:Xiblock} into eight nonnegative blocks,
\begin{equation}
\lambda
=
\bigl(
\lambda^{\mathrm{cap}},
\lambda^{\mathrm{node}},
\lambda^{\mathrm{req}},
\lambda^g,
\lambda^{\mathrm{air}},
\lambda^{\mathrm{inv}},
\lambda^{\mathrm{dem}},
\lambda^{\mathrm{uub}}
\bigr),
\label{eq:lambda_blocks}
\end{equation}
any \(\lambda\in\Lambda_{\omega,\eta}\) yields the pair-specific optimality cut \eqref{eq:innerbenderscut} whose master-variable terms expand into the four operational channels in \eqref{eq:cut_channels} (summarized in Table~\ref{tab:dualblocks}). Scaling the intercept and all coefficient blocks in \eqref{eq:innerbenderscut} by the same positive \(\ell_\infty\) factor normalizes cut magnitudes while preserving its lower-bounding property. When dual multipliers or cut templates are shared across neighboring scenarios for warm-starting, the intercept and all scenario-dependent coefficients are reconstructed strictly from target-pair data \((\omega',\eta')\).

\begin{table}[!t]
\centering
\footnotesize
\caption{Eight dual multiplier blocks in the Layer~3 optimality cut generator.}
\label{tab:dualblocks}
\setlength{\tabcolsep}{3.5pt}
\renewcommand{\arraystretch}{1.13}
\begin{tabularx}{\textwidth}{@{}>{\raggedright\arraybackslash}p{1.65cm}>{\raggedright\arraybackslash}p{5.55cm}X@{}}
\toprule
Dual block & Primal row family & Main effect on cut coefficients in \eqref{eq:cut_channels} \\
\midrule
\(\lambda^{\mathrm{cap}}\) & Post-restoration capacities \eqref{eq:cap1rest}--\eqref{eq:cap1norest} & Prices marginal value of restored throughput. \\
\(\lambda^{\mathrm{node}}\) & Node-level material balance \eqref{eq:nodecons} & Generates \(-\lambda^{\mathrm{node}}\) on staged repair stock \(b^\omega\). \\
\(\lambda^{\mathrm{req}}\) & Arc repair requirements \eqref{eq:reqarc} & Transfers residual repair demand into intercept \(\alpha_c\). \\
\(\lambda^g\) & External repair bounds \eqref{eq:gcap} & Prices scarcity of bounded emergency repair input. \\
\(\lambda^{\mathrm{air}}\) & Layer~3 aerial-bypass limits \eqref{eq:dr1} & Generates depot-activation terms \(\gamma_{\omega,\eta}(\lambda)\) on \(x\). \\
\(\lambda^{\mathrm{inv}}\) & Cumulative depot release \eqref{eq:depotcum} & Prices residual depot stock via \(-\lambda^{\mathrm{inv}}\) on \(I^0 - O^{0,\omega}\). \\
\(\lambda^{\mathrm{dem}}\) & Cumulative demand balance \eqref{eq:shortage} & Prices pre-restoration net delivery via \(-\lambda^{\mathrm{dem}}\) on \(D^{0,\omega}\). \\
\(\lambda^{\mathrm{uub}}\) & Restoration fraction bounds \eqref{eq:ubox} & Caps marginal restoration value on each restorable arc. \\
\bottomrule
\end{tabularx}
\end{table}

We now record the complete finite-convergence and optimality-bound proofs underlying Theorem~\ref{thm:convergence} for Algorithm~\ref{alg:outer}.

\begin{lemma}
\label{lem:innerfinite}
For any fixed feasible first-layer policy \((x,I^0,R^0)\in X\) and disruption scenario \(\omega\in\Omega\), iterating the restricted inner master \eqref{eq:fixedomegaRM} with exact inner separation \eqref{eq:inneroracle} over \(\mathcal V_\omega\) (Step~13 of Algorithm~\ref{alg:outer}) terminates after finitely many iterations and returns the exact scenario recourse value \(Q_\omega(x)\).
\end{lemma}
\begin{proof}
By Proposition~\ref{prop:rso_extreme} and Proposition~\ref{prop:rcr}, \(\Psi_\omega(x,\bar y)\) is attained over finite \(\mathcal V_\omega\) and each fixed-pair LP has a finite optimum. Inserting a copied primal recourse block \eqref{eq:fixedomegaRMz}--\eqref{eq:fixedomegaRMphi} for \(\eta^\star\in\mathcal V_\omega\) enforces \(\varphi_\omega\ge\phi_\omega(x,y,\eta^\star)\) completely in all subsequent iterations, capping the iteration count at \(|\mathcal V_\omega|\). Equivalently, appending affine cuts \eqref{eq:innerbenderscut} at optimal extreme points of \(\Lambda_{\omega,\eta^\star}\) draws from finitely many extreme points across finite \(\mathcal V_\omega\) (Proposition~\ref{prop:innercuts}) without duplication. Upon reaching \(\max_{\eta\in\mathcal V_\omega}\{\phi_\omega(x,\bar y,\eta)-\bar\varphi\}\le 0\), the incumbent solves a relaxation of \eqref{eq:rso_Qomega} while satisfying \(\bar\varphi\ge\Psi_\omega(x,\bar y)\), yielding \(C_{2\omega}(\bar y)+\bar\varphi = Q_\omega(x)\).
\end{proof}

\begin{theorem}
\label{thm:finite}
Assume that \(\Omega\) and each \(\mathcal V_\omega\) (\(\omega\in\Omega\)) are finite, every fixed-pair Layer~3 linear program is solved to global optimality, and each final restricted-master solve returns a valid lower bound with an incumbent satisfying \(\tau_{\mathrm{mip}}\le\varepsilon_{\mathrm{gap}}\). Then Algorithm~\ref{alg:outer} terminates after finitely many inner and outer iterations.
\end{theorem}
\begin{proof}
For any fixed active disruption set \(\mathcal S^{\mathrm{out}}\subseteq\Omega\), each \(\omega\in\mathcal S^{\mathrm{out}}\) triggers only finitely many inner enrichments by Lemma~\ref{lem:innerfinite}, so the inner repeat loop (Steps~4--10) terminates finitely. Whenever \(\Delta^{\mathrm{out},k}>0\), the scenario \(\omega^\star\) from \eqref{eq:worstout} belongs to \(\Omega\setminus\mathcal S^{\mathrm{out}}\) and enters \(\mathcal S^{\mathrm{out}}\) at most once, bounding outer enrichments by \(|\Omega|\). Once \(\mathcal S^{\mathrm{out}}=\Omega\) and all active inner violations vanish, \(\mathrm{UB}^k\) matches the final restricted-master objective within \(\tau_{\mathrm{mip}}\le\varepsilon_{\mathrm{gap}}\), triggering termination under \eqref{eq:gaptest}.
\end{proof}

\begin{corollary}
\label{cor:budget}
Under the hypotheses of Theorem~\ref{thm:finite}, when copied primal recourse blocks \eqref{eq:fixedomegaRMz}--\eqref{eq:fixedomegaRMphi} are inserted, each \(\omega\in\Omega\) triggers at most \(|\mathcal V_\omega|\) primal-block activations, the outer loop adds at most \(|\Omega|\) scenarios, and total distinct primal-block activations across the run are bounded by
\begin{equation}
\sum_{\omega\in\Omega} |\mathcal V_\omega|.
\label{eq:total_block_budget}
\end{equation}
When affine extreme-point cuts \eqref{eq:innerbenderscut} are used instead, total inner cuts are bounded by the finite sum of extreme-point counts of \(\Lambda_{\omega,\eta}\) over all \(\omega\in\Omega\) and \(\eta\in\mathcal V_\omega\).
\end{corollary}
\begin{proof}
Each copied primal block for \((\omega,\eta)\) enforces \(\varphi_\omega\ge\phi_\omega(x,y^\omega,\eta)\) completely and enters at most once, giving at most \(|\mathcal V_\omega|\) activations per \(\omega\) and at most \eqref{eq:total_block_budget} globally. Under extreme-point cuts, no extreme point of \(\Lambda_{\omega,\eta}\) is separated twice, and the outer loop adds each \(\omega\in\Omega\) at most once.
\end{proof}

\begin{theorem}
\label{thm:exact}
Under the hypotheses of Theorem~\ref{thm:finite}, suppose Algorithm~\ref{alg:outer} terminates under \eqref{eq:gaptest}. Then the returned first-layer policy is \(\varepsilon_{\mathrm{gap}}\)-optimal, within solver tolerances, for Problem~\(P_{\mathrm{RSO}}\) over \(\Omega\) and \(\{\mathcal V_\omega\}_{\omega\in\Omega}\); in exact arithmetic with \(\varepsilon_{\mathrm{gap}}=0\), it is globally optimal.
\end{theorem}
\begin{proof}
Let \(Z^\star\) be the optimal value of \eqref{eq:rso_main}. At iteration \(k\), Proposition~\ref{prop:validLB} yields \(\mathrm{LB}^k\le Z^\star\), whereas evaluating the feasible incumbent \((x^k,(I^0)^k,(R^0)^k)\) over all \(\omega\in\Omega\) via Lemma~\ref{lem:innerfinite} yields \(Z^\star\le\mathrm{UB}^k\) and hence \(Z^\star\le\overline Z^k=\min_{t\le k}\mathrm{UB}^t\). Combining both inequalities gives
\begin{equation}
\mathrm{LB}^k \le Z^\star \le \overline Z^k,
\label{eq:app_sandwich}
\end{equation}
so \eqref{eq:gaptest} guarantees that the incumbent attaining \(\overline Z^k\) lies within relative gap \(\varepsilon_{\mathrm{gap}}\) of \(Z^\star\).
\end{proof}

On any active subset \(\mathcal S^{\mathrm{out}}\) and \(\{\mathcal S_\omega^{\mathrm{in}}\}\), the copied-primal restricted master and the complete extreme-point dual-cut master share the identical projected feasible set and optimal value in \((x,I^0,R^0,\{y^\omega,\varphi_\omega\},\{\theta_\ell\})\) by strong duality \eqref{eq:abstractdual_affine}. Proving optimality via \eqref{eq:app_sandwich} and \eqref{eq:gaptest} requires only a valid relaxation bound \(\mathrm{LB}^k\) and complete incumbent evaluation over \(\Omega\), without constructing a globally exact epigraph description of \(Q_\omega(x)\) over the entire domain \(X\).

\begin{remark}
\label{rem:app_scope}
The convergence and bound guarantees above hold strictly over the explicitly enumerated finite scenario sets \(\Omega\) and \(\{\mathcal V_\omega\}_{\omega\in\Omega}\) under full inner and outer evaluation, and do not extend automatically to continuous separation over \(\mathcal U_\omega^M\) or heuristic stopping rules.
\end{remark}

\section{Calibration Sources and Extended Evaluation Data}
\label{app:supplements}

Table~\ref{tab:app_data_links} catalogs the public manuals anchoring engineering parameter ranges in Section~\ref{subsec:exp_design} (rather than fitting a local historical hazard model).

\begin{table}[!ht]
\centering
\footnotesize
\caption{Public reference documents guiding test-case calibration.}
\label{tab:app_data_links}
\setlength{\tabcolsep}{4pt}
\renewcommand{\arraystretch}{1.08}
\begin{tabularx}{\textwidth}{@{}>{\raggedright\arraybackslash}p{6.2cm}>{\raggedright\arraybackslash}X@{}}
\toprule
Calibration aspect & Public reference document \\
\midrule
Road and bridge damage-state guidance & \href{https://www.fema.gov/sites/default/files/documents/fema_hazus-earthquake-model-technical-manual-6-1.pdf}{FEMA Hazus 6.1 Earthquake Model Technical Manual} \\
Hazus inventory and model guidance & \href{https://www.fema.gov/sites/default/files/documents/fema-hazus-6.1-earthquake-model-user-guidance.pdf}{FEMA Hazus 6.1 Earthquake Model User Guidance} \\
Preparedness and infrastructure risk context & \href{https://www.govinfo.gov/content/pkg/CMR-HS5_100-00193235/pdf/CMR-HS5_100-00193235.pdf}{FEMA 2024 National Preparedness Report} \\
Systemic disaster risk context & \href{https://www.undrr.org/gar}{UNDRR Global Assessment Report on Disaster Risk Reduction} \\
Humanitarian relief operations context & \href{https://publications.wfp.org/2024/en/annual-report/}{WFP Annual Review 2024} \\
Logistics coordination context & \href{https://logcluster.org/en/logistics-cluster-annual-report-2024}{Logistics Cluster Annual Report 2024} \\
\bottomrule
\end{tabularx}
\end{table}

Table~\ref{tab:app_eval_coverage} records complete discrete-scenario evaluation across all four solved cases under a \(10^{-6}\) relative MIP tolerance; in the B24 and C30 ``Fixed RSO design'' rows, committed \((x,I^0,R^0)\) is held fixed while post-disaster recourse is re-evaluated to optimality over every \(\omega\in\Omega\) and \(\eta\in\mathcal V_\omega\).

\begin{table}[!ht]
\centering
\footnotesize
\begin{threeparttable}
\caption{Complete discrete-scenario evaluation across solved test cases.}
\label{tab:app_eval_coverage}
\setlength{\tabcolsep}{6pt}
\renewcommand{\arraystretch}{1.08}
\begin{tabular*}{\textwidth}{@{\extracolsep{\fill}}llcccc@{}}
\toprule
Case & Method / design & Reps. & \makecell{Scenarios\\evaluated} & \makecell{Pairs\\evaluated} & \makecell{Final\\gap} \\
\midrule
A12 & EF               & 8  & 8/8   & 40  & reference \\
A12 & NCCG             & 8  & 8/8   & 40  & \(<10^{-6}\) \\
B24 & Fixed RSO design & 10 & 12/12 & 72  & \(<10^{-6}\) \\
B36 & NCCG             & 10 & 16/16 & 128 & \(<10^{-6}\) \\
C30 & Fixed RSO design & 10 & 16/16 & 96  & \(<10^{-6}\) \\
\bottomrule
\end{tabular*}
\begin{tablenotes}[flushleft]
\scriptsize
\item \textit{Notes.} Reps.\ denotes replications; Scenarios evaluated and Pairs evaluated report the counts of \(\omega\in\Omega\) and \(\sum_{\omega\in\Omega}|\mathcal V_\omega|\) evaluated prior to termination.
\end{tablenotes}
\end{threeparttable}
\end{table}

Table~\ref{tab:app_worsening_ext} supplements Table~\ref{tab:oos} with intermediate Mild (\(1.05\)) and Medium (\(1.10\)) outcomes alongside full-ladder shortage costs and external repair shares on B24.

\begin{table}[!ht]
\centering
\footnotesize
\begin{threeparttable}
\caption{Extended worsening-ladder metrics on B24: intermediate rungs, shortage cost, and external repair (\(1{,}000\) realizations per setting).}
\label{tab:app_worsening_ext}
\setlength{\tabcolsep}{3.5pt}
\renewcommand{\arraystretch}{1.08}
\begin{tabular*}{\textwidth}{@{\extracolsep{\fill}}lccccccccc@{}}
\toprule
\multirow{2}{*}{Policy}
& \multicolumn{3}{c}{Mild (\(1.05\))} & \multicolumn{3}{c}{Medium (\(1.10\))} & \multicolumn{3}{c}{Shortage cost / Ext.\ repair} \\
\cmidrule(lr){2-4}\cmidrule(lr){5-7}\cmidrule(lr){8-10}
& \makecell{90\%\\tail} & \makecell{Fill\\rate} & \makecell{Ext.\\rep.}
& \makecell{90\%\\tail} & \makecell{Fill\\rate} & \makecell{Ext.\\rep.}
& Baseline & Severe & Extreme \\
\midrule
DN           & 2426.5 & 87.1\% & 0.7\% & 2782.6 & 83.2\% & 1.4\% & 487.1 / 0.3\% & 1517.1 / 3.1\%  & 2094.4 / 7.3\%  \\
MS           & 2122.4 & 93.4\% & 1.3\% & 2489.3 & 89.8\% & 2.2\% & 243.3 / 0.6\% & 1142.3 / 4.1\%  & 1733.0 / 9.7\%  \\
SP           & 1251.4 & 99.5\% & 5.2\% & 1609.7 & 99.2\% & 7.5\% & 12.9 / 4.0\%  & 172.8 / 12.1\%  & 513.4 / 19.6\%  \\
Proposed RSO & 1153.7 & 99.6\% & 4.0\% & 1482.1 & 99.3\% & 5.6\% & 9.9 / 3.3\%   & 153.9 / 10.4\%  & 474.0 / 18.1\%  \\
Pooled RO    & 899.6  & 99.6\% & 0.1\% & 1144.6 & 99.4\% & 0.4\% & 7.0 / 0.0\%   & 115.5 / 2.2\%   & 374.4 / 4.6\%   \\
\bottomrule
\end{tabular*}
\begin{tablenotes}[flushleft]
\scriptsize
\item \textit{Notes.} The rightmost three columns pair mean aggregate shortage penalty cost with external emergency repair share under Baseline (\(1.00\)), Severe (\(1.20\)), and Extreme (\(1.30\)), complementing Table~\ref{tab:oos} and Figure~\ref{fig:robustness}.
\end{tablenotes}
\end{threeparttable}
\end{table}

Across all five stress rungs in Table~\ref{tab:app_worsening_ext}, Proposed RSO keeps aggregate shortage penalty costs roughly \(77\%\)--\(98\%\) below DN and consistently relies less on external emergency repair than SP, corroborating the smooth degradation trajectories reported in Section~\ref{subsec:structural_policy}.

\end{document}